\documentclass[journal]{IEEEtran}

\usepackage{color}
\usepackage{balance}

\usepackage{amssymb,amsfonts}
\usepackage{mathtools} 
\usepackage{amsmath, amsthm}
\usepackage{algorithm}
\usepackage{algpseudocode}

\usepackage{comment}
\usepackage{booktabs}
\usepackage{multirow}
\usepackage{tabularx}
\usepackage{array}
\usepackage{makecell}
\usepackage{comment}
\usepackage{graphicx}
\usepackage[font=footnotesize]{caption}
\usepackage{subcaption}
\usepackage{float}

\usepackage{geometry}

\usepackage{enumitem}

\usepackage{cite}
\usepackage[hidelinks]{hyperref}

\title{Delay-aware data center investments under flexible interconnections}

\author{Nicolas Tselentis\textsuperscript{1}, Ruaridh Macdonald\textsuperscript{2}, Mario Palone\textsuperscript{1}, and Deepjyoti Deka\textsuperscript{2*}
 \thanks{\textsuperscript{1}EPFL - Swiss Federal Technology Institute of Lausanne
 Emails: {\tt\small \{nicolas.tselentis,mario.paolone\}@epfl.ch},\\
 \textsuperscript{2}MIT Energy Initiative, MIT, Cambridge, Massachusetts, USA 
 Emails: {\tt\small \{rmacd,deepj87\}@mit.edu}, \textsuperscript{*}(corresponding author)}}
 \vspace{-1em}

\begin{document}
\maketitle

\begin{abstract}
Data center construction often outpaces the transmission reinforcement required for grid interconnection. Flexible connections and on-site generation can accelerate deployment, but their value depends on delivery uncertainty, reliability, and unserved-compute costs. We develop a framework for developers to select co-located generation, backup, and conditional-firm grid access while anticipating transmission upgrades determined by the serving utility. A two-stage formulation couples investments with multi-period DC security-constrained optimal power flow recourse under normal, peak, and contingency conditions. Crucially, an explicit opportunity cost for delayed energization captures the economic value of earlier power access. Empirical lead-time quantiles and progressive transmission availability encode the developer's planning conservatism regarding upgrade completion. The problem is solved using Benders decomposition. A 500 MW IEEE 118-bus case study shows that higher values of earlier service favor co-located generation, while optimistic delivery assumptions expose developers to substantial cost overruns. Location, workload flexibility, and emissions costs further shape investment choices.
\end{abstract}

\begin{IEEEkeywords}
Data centers, flexible interconnection, transmission expansion planning, co-located generation, infrastructure lead times, Benders decomposition.
\end{IEEEkeywords}

\section{Introduction}
\label{sec:introduction}
The growth of artificial intelligence and cloud computing is increasing both the size
and the geographic concentration of data center electricity demand~\cite{shehabi2024}. A request for several hundred megawatts at one point of interconnection can require substantial network reinforcement before power can be delivered
reliably, even when system-wide generation capacity is adequate. The scope of these
upgrades is established by a load-interconnection study, whose study,
permitting, and construction stages extend over several years~\cite{doe2023ntn}. The wait time is exacerbated by a rapidly growing queue of large-load
requests~\cite{ercot2025_llis}, increasing the mismatch between facility readiness and
power availability: a completed data center that cannot be energized forgoes computing
revenue for every year of delay. ``Time to power" is therefore an economic variable
in facility planning, not a scheduling detail~\cite{arora2025hyperscaler}.

Flexible or conditional-firm interconnection is one way to reduce time to energization decouple load growth from the
transmission build schedule~\cite{ferc2026largeload, brattle2026interconnection}.
Under a conditional-firm agreement, a facility can draw up to its agreed supply level during normal operation while accepting specified reductions during stressed conditions.~\cite{brattle2026interconnection,
romeo2025nonfirm,camus2025}. The facility can honor that reduction in
three ways: backup resources can replace the interrupted supply while computing service
continues; flexible workloads can be reduced or deferred; and continuously operated
behind-the-meter co-located generation can lower the net grid draw that must be
requested in the first place. Transmission reinforcement built by the utility, and co-located generation and
backup built by the datacenter developer thus differ in their operating roles and their lead times~\cite{arora2025hyperscaler}.

For a data center developer at a fixed site, this creates two linked choices: how much continuously operated co-located generation and backup capacity to install, and how much firm and conditional-firm grid access to request. As the network reinforcement and operations to support grid draw are handled by the utility, the data center developer must therefore evaluate customer-side investments alongside the anticipated transmission investments and operating decisions of the serving utility for each connection option.
Further, the preferred portfolio depends jointly on the value of computing service, and the assumed construction schedule at the selected site.

\paragraph*{Related work}
Generation and transmission capacity expansion planning (CEP) is a mature area of
power-system research~\cite{krishnan2016}. Existing formulations coordinate generation,
storage, and network investments to accommodate projected demand growth
and renewable integration over long horizons for regional-scale
grids~\cite{krishnan2016,lee2025canopi}, with stochastic and multistage variants allowing
investments to adapt as uncertainty is revealed~\cite{khorramfar2026}. Load interconnection poses a narrower question where network and facility reinforcements are determined to serve a new load at a given location in a utility-scale
system.\footnote{We consider steady-state network
constraints; dynamic performance, including stability, is assumed to be assessed
separately.} Relative to system planning, the interconnection study, in particular the effect of upgrade completion times, has received attention only recently. Empirical studies of generation and load interconnection queues document long
and highly variable completion times~\cite{lbnl_queue_2025,doe2023ntn} arising from study and permitting processes and from equipment supply chains~\cite{yao2026supplychains}.

Two strands of work seek to shorten that wait. Regulatory proposals and
filings consider flexible or non-firm access~\cite{ferc_order2023,romeo2025nonfirm},
while technical alternatives to conventional reinforcement include flexible
workloads~\cite{Norris2025}, grid services from storage--compute
flexibility~\cite{liu2026watts}, and grid-enhancing technologies such as dynamic line
rating~\cite{zhan2018stochastic}. \cite{camus2025} and~\cite{epri2025reconciling} compare grid-connected and flexible energy strategies. Large-load flexibility has
also been embedded in expansion planning, through reliability tranches~\cite{zuluaga2025nodal} and through firm and interruptible tiers with
transmission-capacity derating~\cite{khanal2026shift}, although neither imposes $N-1$ security constraints. Explicit $N-1$ screening has been applied to
\emph{prescribed} firm and flexible net-load profiles for siting~\cite{kim2026siting},
but the firm--flexible split and customer-side investments are not optimized. Collectively, these studies either fix the flexibility profile and test security, or optimize flexibility while relaxing security. Crucially they do not price the delay within the optimization.

\paragraph*{Our approach and contributions}
To the best of our knowledge, no prior work jointly addresses the
conditional-firm interconnection problem studied here
: a fixed-site large-load developer optimizing on-site investments while accounting for the costs and delivery schedules of utility-required transmission upgrades, under uncertain completion times and an explicit value for earlier energization. To that end, we develop a two-stage investment--operation optimization framework in which investment and upgrade decisions made at the start of the
planning horizon are coupled to multi-period,
delay-aware $N-1$ DC security-constrained optimal power flow (SCOPF) recourse. Our contributions are threefold:
\begin{itemize}
\item We capture the distinct roles of co-located generation in enabling service before transmission upgrades are complete and backup in maintaining computing service during conditional-firm events. The optimized portfolio balances capital and operating costs against the opportunity cost of unserved compute, and is obtained using Benders decomposition.
\item We represent transmission availability using empirical lead-time quantiles and a progressive commissioning ramp. The developer's planning conservatism selects the assumed completion horizon, while fixed-portfolio stress tests quantify exposure to delivery overruns.

\item For a 500~MW data center on the IEEE~118-bus system, the baseline portfolio achieves full operation by year~4 despite a 7.08-year transmission completion horizon. Higher unserved-compute costs and more conservative schedules favor co-located generation, while optimistic portfolios can incur costs exceeding $1.5$ times their planned value under a three-year additional delay. Allowing 15\% of computing demand to be deferred by four hours reduces diesel backup requirements from approximately 114 to 39~MW.
\end{itemize}

The rest of the paper is organized as follows. Section~\ref{sec:framework} introduces the model for investment and operations under flexible grid interconnection, and lead-time
treatment. Section~\ref{sec:formulation} presents the two-stage
optimization problem and its decomposition. Section~\ref{sec:setup} describes the case
study, Section~\ref{sec:results} reports results, and Section~\ref{sec:discussion}
discusses scope before the conclusion in Section \ref{sec:conclusion}.
\section{Grid Interconnection Model and Lead-Time Calibration}
\label{sec:framework}
\begin{figure}[!t]
\centering
\includegraphics[width=\columnwidth]{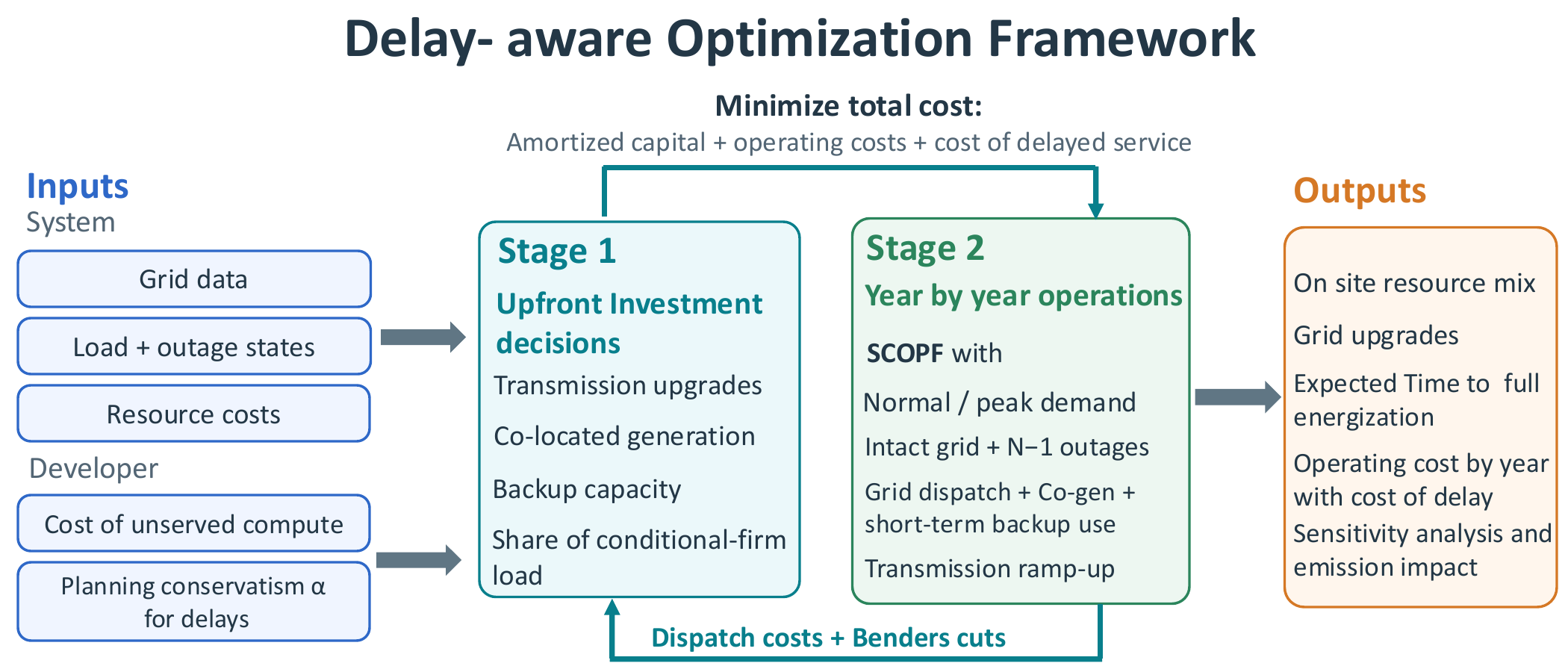}
\caption{Illustration of the proposed framework that explicitly encodes developer pragmatism regarding delay, and opportunity cost of unserved compute}
\label{fig:framework}
\end{figure}
In this study, we develop a framework for a data center developer to jointly optimize investments in continuously operated co-located generation and backup capacity and the firm and conditionally available components of its grid-supply request at a fixed site.
The serving utility determines the transmission reinforcement needed to accommodate these requirements. The formulation jointly represents customer-side investments and utility-side reinforcement to minimize total investment costs, operating costs, and the opportunity cost of computing services
not provided while awaiting power. The framework is illustrated in Fig.~\ref{fig:framework}.

This section introduces the grid-demand and contingency states (Section~\ref{sec:security_states}), the investment choices and resulting grid-supply requirements
(Section~\ref{sec:decisions}), and the transmission completion-time model (Section~\ref{sec:empirical_leadtime}).

\subsection{Grid and Load Scenarios}
\label{sec:security_states}
The power grid is modeled as a graph $(\mathcal B,\mathcal E)$ with bus set $\mathcal B$, branch set $\mathcal E$, and generator set $\mathcal G$. Each oriented branch $\ell=(i,j)\in\mathcal E$ has initial thermal capacity $\bar p_\ell$ and susceptance $b_\ell$, used in a DC power flow model.

Let $\Omega$ comprise representative nominal and peak grid-demand
scenarios. Each scenario $\omega$ specifies existing demand
$d_{i,t}^{\omega}$ at bus $i$ and carries weight $\pi_\omega$.
The nominal-load scenario is denoted by $\omega_{\mathrm{nom}}$.
Let $\mathcal K=\{0,1,\ldots,K\}$ index the intact network ($k=0$) and the screened single-line outages. Treating these outages as equally likely with total weight $\pi_{\mathrm{out}}$,
the combined load--network state weights are
\begin{equation}
\beta_{\omega,k}=
\begin{cases}
\pi_\omega(1-\pi_{\mathrm{out}}),&k=0,\\
\pi_\omega\pi_{\mathrm{out}}/K,&k=1,\ldots,K.
\end{cases}
\label{eq:state_weights}
\end{equation}
These weights capture the assumed frequencies of the representative
operating states for cost evaluation.
\subsection{Investment Choices}
\label{sec:decisions}
Let $\mathcal T=\{0,\ldots,T\}$ denote
the simulated operational years. Costs over an asset lifetime $A>T$ are evaluated by extending
the final operating state beyond year $T$.\footnote{The case study uses $T=9$ and $A=15$.} The developer occupies a fixed site and requests target demand
$P_{\mathrm{DC}}$, with the facility ready in year
$t_{\mathrm{on}}$. We attribute limitations on grid supply to insufficient transmission capacity. 

For the requested grid service, the serving utility determines transmission reinforcement, represented by $x_\ell\geq0$, the additional thermal capacity ordered on branch $\ell$. An upgrade relaxes the thermal limit without changing branch reactance, following~\cite{shortle2013transmission,minoia2006reference}.

We consider two on-site generation resources at the datacenter. Capacity $x_{\mathrm{cogen}}\geq0$ denotes continuously operated co-located generation, available after a deterministic lead time $L_{\mathrm{cogen}}$. Capacity $x_{\mathrm{bk}}\geq0$ is backup that is available as soon as the facility is ready, at $t_{\mathrm{on}}$. Backup dispatch is restricted to short-term operation during peak-load or contingency states. 

Facility demand and commissioned co-located generation are
\begin{align}
L_t
=\mathbf 1_{\{t\geq t_{\mathrm{on}}\}}P_{\mathrm{DC}},
\qquad
p_t^{\mathrm{cogen}}
=\mathbf 1_{\{t\geq L_{\mathrm{cogen}}\}}
x_{\mathrm{cogen}}.
\label{eq:local_availability}
\end{align}
The annual planning variable $\rho_t$ is the portion of demand $L_t$ that remains unserved because power is unavailable and is
common to all operating states in year $t$. The variable
$r_t^{\omega,k}$ denotes backup dispatch in load scenario
$\omega$ and network state $k$. Net grid draw is therefore
\begin{align}
q_t^{\omega,k}
&=L_t-p_t^{\mathrm{cogen}}-\rho_t-r_t^{\omega,k},
\text{~~where}\label{eq:grid_draw}\\
0&\leq r_t^{\omega,k}
\leq\mathbf 1_{\{t\geq t_{\mathrm{on}}\}}x_{\mathrm{bk}}.
\nonumber
\end{align}
We exclude backup dispatch in the nominal-load, intact-network state. The requested grid supply in that state is
\begin{equation}
G_t=L_t-p_t^{\mathrm{cogen}}-\rho_t
=q_t^{\omega_{\mathrm{nom}},0}.
\label{eq:nominal_grid_request}
\end{equation}
Available backup capacity determines the maximum portion of the nominal grid request that the facility can replace during stressed conditions, while the remaining requirement must be supplied by
the grid. The firm--conditional split is therefore optimized implicitly through on-site resource sizing and the served-load trajectory.

\begin{figure}[!t]
\centering
\includegraphics[width=0.95\columnwidth]{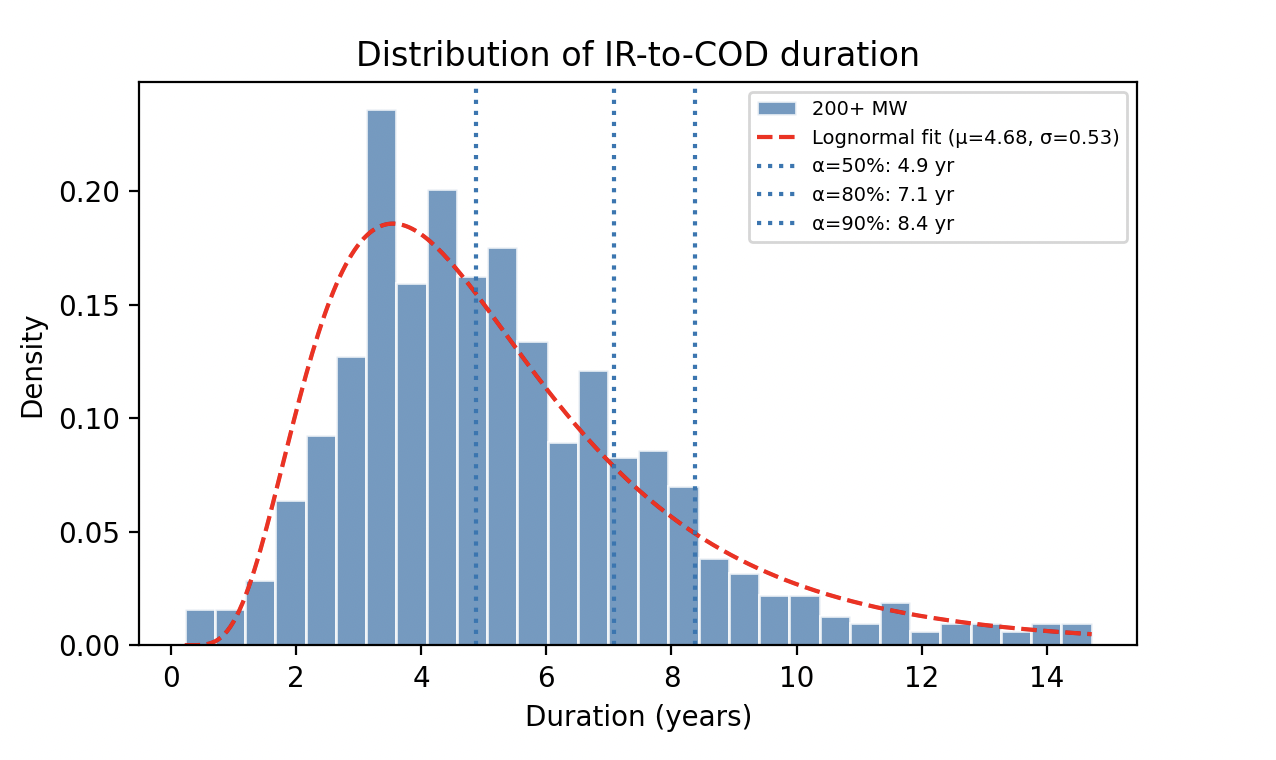}
\caption{Empirical IR-to-COD durations for the 649 completed projects of at least 200~MW used in the lead-time calibration. The fitted curve is illustrative; the optimization uses the empirical CDF 
}
\label{fig:ir_cod}
\end{figure}
\subsection{Completion-Time Distribution and Availability}
\label{sec:empirical_leadtime}
Because the value of a transmission order depends on when it can be used,
we calibrate completion times empirically from the LBNL interconnection queue
data~\cite{lbnl_queue_2025}. We retain 649 completed projects with nameplate capacity of
at least 200~MW and commercial operation dates between 2010 and 2025. Their
interconnection-request-to-commercial-operation durations have a mean of 5.3~years, a
median of 4.9~years, and a standard deviation of 2.5~years, over an observed range of
0.2--14.7~years, as shown in Fig.~\ref{fig:ir_cod} and Table~\ref{tab:quantiles}.

\begin{table}[!ht]
\caption{Empirical Grid-Connection Completion-Time Quantiles}
\label{tab:quantiles}
\centering
\begin{tabular}{ccc}
\hline
Conservatism $\alpha$&Years&Months\\
\hline
0.25&3.52&42.3\\
0.50&4.87&58.4\\
0.75&6.67&80.1\\
0.80&7.08&85.0\\
0.90&8.38&100.5\\
0.95&10.15&121.8\\
\hline
\end{tabular}
\end{table}

We use this observed dispersion as a proxy for schedule uncertainty and
let the developer choose how much of it to plan against. Let $\widetilde T$ be the
random completion duration with CDF $F$, estimated empirically by $\widehat F$, and let
$\alpha\in(0,1)$ be the developer's planning conservatism. Any reference horizon
$T_{\mathrm{plan}}$ satisfying
\begin{equation}
\mathbb{P}(\widetilde T\leq T_{\mathrm{plan}})\geq\alpha
\label{eq:chance_constraint}
\end{equation}
must obey $T_{\mathrm{plan}}\geq F^{-1}(\alpha)$, with $F^{-1}$ the generalized quantile
function. We therefore set
\begin{equation}
T^*(\alpha)=\widehat F^{-1}(\alpha),
\label{eq:empirical_quantile}
\end{equation}
so that a larger $\alpha$ corresponds to a longer assumed build and hence
a more conservative plan.

For the grid capacity ordered for each line $\ell$, the fraction available $h$ years later follows a
progressive ramp
\begin{align}
f_\alpha(h)&=\min\{h/T^*(\alpha),1\},\qquad h\geq0,
\label{eq:ramp_coeff}\\
\hat x_{\ell,t}&= f_\alpha(t)x_{\ell}.
\label{eq:available_expansion}
\end{align}
The linear ramp represents partial commissioning before an order is fully delivered. We assume upgrades on different branches can proceed in parallel without directly delaying one another, using
a common fractional availability profile. The completion horizon does not depend on ordered capacity. Section~\ref{sec:confidence_results} reports how $\alpha$ shapes the selected portfolio, and Section~\ref{sec:oos_results} evaluates those portfolios against realized delays. The next section presents the formulation for determining optimal investment plan for the conditional-firm interconnection. 

\section{Security-Constrained Planning Formulation}
\label{sec:formulation}
We assume that the data center developer uses representative network models, demand scenarios, and contingency sets as a proxy for the utility's interconnection assessment to anticipates
the grid reinforcements for candidate grid-supply requests. We formulate a coordinated two-stage planning problem that couples the developer's on-site investment choices and requests for firm and conditional-firm grid access with the serving utility's transmission reinforcement decisions. The master problem selects the investment portfolio (Section~\ref{sec:master}), while year- and scenario-specific SCOPF subproblems evaluate the resulting operations under the
assumed infrastructure delivery schedule
(Section~\ref{sec:subproblem}). Section~\ref{sec:benders} presents their coupling through Benders decomposition.
\subsection{Economic Objective and Master Problem}
\label{sec:master}
Let $c_\ell$ \footnote{$c_\ell$ varies with line length.} be the investment cost per megawatt of capacity added on branch $\ell$, and
let $c_{\mathrm{cogen}}^I$ and $c_{\mathrm{bk}}^I$ be the on-site-resource capital costs. The total investment cost is given by 
\begin{equation}
C_I(x)=
\sum_{\ell\in\mathcal E}c_\ell x_{\ell}
+c_{\mathrm{cogen}}^Ix_{\mathrm{cogen}}
+c_{\mathrm{bk}}^Ix_{\mathrm{bk}},
\label{eq:investment_cost}
\end{equation}
Over the period $\mathcal{T}$, the opportunity cost of unserved compute is given by $c_P\rho_t$ in year $t$, where $c_P$ is the opportunity cost of unserved computing demand per MW-year and $\rho_t$ is the unserved computing demand.
The variable operating costs at year $t$ for load scenario $\omega$ is given by the lower-level value $Q_t^\omega$, defined in Section~\ref{sec:subproblem}. The master approximates this from below using epigraph variables $\eta_t^\omega$.

We consider annual discount rate $n$ for capital and operating costs. Let \begin{align}
\gamma_0&=\frac{1}{A}\sum_{a=0}^{A-1}(1+n)^{-a},
\label{eq:capital_weight}\\
w_t&=
\begin{cases}
(1+n)^{-t},&t<T,\\
\displaystyle\sum_{a=T}^{A-1}(1+n)^{-a},&t=T.
\end{cases}
\label{eq:operating_weight}
\end{align}
Multiplying capital cost by $\gamma_0$ discounts equal payments of
$C_I/A$ over the asset life $A$. For operating costs, $w_t$ discounts it at time $t$. The terminal weight $w_T$ assumes dispatch and service level remain at the year-$T$ state for the rest of the lifetime.

The master problem is given by:
\begin{subequations}
\label{eq:master}
\begin{align}
\min_{x,\rho,\eta}\quad&
\gamma_0C_I(x)
+\sum_{t\in\mathcal T}w_t
\left(c_P\rho_t+\sum_{\omega\in\Omega}\eta_t^\omega\right)
\label{eq:master_obj}\\
\text{s.t.}\quad
&0\leq\rho_t\leq L_t,\quad t\in\mathcal T,
\label{eq:planning_bounds}\\
&\eta_t^\omega\geq
Q_t^\omega(\bar{z}^j)
+(v_{t,\omega}^j)^\top(z-\bar{z}^j),~~j\in\{1,...\} 
\label{eq:master_cuts}\\
&(x_\ell)_{\ell\in\mathcal E},x_{\mathrm{cogen}},x_{\mathrm{bk}}\geq0,
\label{eq:master_nonnegative},\\
& \sum_{\ell\in\mathcal E}x_{\ell}
+x_{\mathrm{cogen}}+x_{\mathrm{bk}}\leq\bar X.\label{eq:master_cap}
\end{align}
\end{subequations}
where~\eqref{eq:master_obj} includes supporting cuts from subproblems in each iteration $j$, described in Section~\ref{sec:subproblem} and~\ref{sec:benders}. Note that only one epigraph variable is needed per $(t,\omega)$, i.e. year and load scenario, because each subproblem already spans the full contingency set $\mathcal K$. Constraint~\eqref{eq:master_cap} imposes an aggregate capacity cap
$\bar X$, calibrated from a single-period, grid-only reference plan
without construction delays. Under the progressive
commissioning model, larger transmission orders increase early
available capacity without extending the completion horizon. The cap restricts enlargement of the construction plan to accelerate energization, consistent with the guideline of meeting identified needs while avoiding overbuilding \cite{ferc1920}. Its impact is examined in Appendix~\ref{appdx:cap} and Section \ref{sec:discussion}.

\subsection{SCOPF Dispatch Subproblem}
\label{sec:subproblem}
One subproblem is solved per (year, load) scenario $(t,\omega)$ and internalizes operations for the intact-network ($k=0$) and all screened contingencies ($k>0$) in $\mathcal K$. This is encoded as a contingency-constrained Optimal Power Flow (SCOPF) with generator ramp-limited re-dispatch and back-up dispatch for contingencies. Let $H=8760$~h/year. The operating costs are all expressed in \$/MWh: $c_g$ is the marginal cost of grid generator $g$ (fuel plus variable O\&M);
$c_{\mathrm{cogen}}^{O}$ is the fuel and variable O\&M cost of the co-located unit. The technology-specific coefficient $c_{\mathrm{bk}}^{O}$
represents the variable cost of backup dispatch.
Multiplication by $H=8760$~h/year converts weighted
representative powers into annual energy. At the candidate master variables be $\bar{z}\equiv ((\bar x_\ell)_{\ell\in\mathcal E},\bar{x}_{\mathrm{cogen}},\bar{x}_{\mathrm{bk}},(\bar{\rho}_t)_{t\in \mathcal{T}})$. The subproblem $Q_t^{\omega}\bigl(\bar{z}\bigr)$ at $(t,\omega)$ is formulated as:

\begin{subequations}
\label{eq:subproblem}
\allowdisplaybreaks 
\begin{align}
 \min_{p_g,\,P,\,\theta,\,r,\,\xi}& ~~ 
 H\sum_{{k\in\mathcal K}}\beta_{\omega,k}
 \Bigl[\sum_{g\in\mathcal G}c_g\,p_{g,t}^{\omega,k}
 + c_{\mathrm{cogen}}^{O}\,p_t^{\mathrm{cogen}}
 + c_{\mathrm{bk}}^{O}\,r_t^{\omega,k}\Bigr]
 \nonumber\\[2pt]
 &+ \kappa\sum_{{k\in\mathcal K}}\sum_{\ell\in\mathcal E}
 \xi_{\ell,t}^{\omega,k}
 \label{eq:sub_obj}\\[4pt]
 \text{s.t.}~ &
 \sum_{g\in\mathcal G_i}p_{g,t}^{\omega,k}
 - d_{i,t}^{\omega}
 - \mathbf 1_{\{i = i_{\mathrm{DC}}\}}
 \bigl(L_t - p_t^{\mathrm{cogen}} - \bar{\rho}_t - r_t^{\omega,k}\bigr)
 \nonumber\\
 &\qquad = \sum_{l\in\mathcal E}A_{i\ell}P_{\ell,t}^{\omega,k},
 \quad \forall\, i\in\mathcal B,\ {\forall\, k\in\mathcal K}
 \label{eq:balance}\\[4pt]
 &
 \bigl|P_{\ell,t}^{\omega,k} - b_\ell\bigl(\theta_{i,t}^{\omega,k}-\theta_{j,t}^{\omega,k}\bigr)\bigr|
 \leq
 M\bigl(1-s_\ell^k\bigr),
 \nonumber\\
 &\qquad \forall\, \ell=(i,j)\in\mathcal E,\ {\forall\, k\in\mathcal K}
 \label{eq:physics}\\[4pt]
 &
 \bigl|P_{\ell,t}^{\omega,k}\bigr|
 \leq s_\ell^k\bigl(\bar p_\ell + \hat x_{\ell,t} + \xi_{\ell,t}^{\omega,k}\bigr),
 \quad \forall\, \ell\in\mathcal E,\ {\forall\, k\in\mathcal K}
 \label{eq:sub_capacity}\\[4pt]
 &
 (1-\delta_{\mathrm r})\,p_{g,t}^{\omega,0}
 \leq p_{g,t}^{\omega,k}
 \leq (1+\delta_{\mathrm r})\,p_{g,t}^{\omega,0},
 \nonumber\\
 &\qquad \forall\, g\in\mathcal G,\
 {\forall\, k\in\mathcal K\setminus\{0\}}
 \label{eq:recourse}\\[4pt]
 &
 \bar{\rho}_t + r_t^{\omega,k} \leq L_t - p_t^{\mathrm{cogen}},
 \quad {\forall\, k\in\mathcal K}
 \label{eq:curt_limit}\\[4pt]
 &
 r_t^{\omega,k} \leq \mathbf 1_{\{t\geq t_{\mathrm{on}}\}}\,\bar{x}_{\mathrm{bk}},
 \quad {\forall\, k\in\mathcal K}
 \label{eq:op_limit}\\[4pt]
 &
 r_t^{\omega_{\mathrm{nom}},\,0} = 0
 \label{eq:backup_no_normal}\\[4pt]
 &
 \theta_{i_{\mathrm{ref}},t}^{\omega,k} = 0,
 \quad {\forall\, k\in\mathcal K}
 \label{eq:slack}\\[4pt]
 &
 p_g^{\min} \leq p_{g,t}^{\omega,k} \leq p_g^{\max},\quad
 r_t^{\omega,k}\geq 0,\quad
 \xi_{\ell,t}^{\omega,k}\geq 0,
 \nonumber\\
 &\qquad \forall\, g\in\mathcal G,\ \forall\, \ell\in\mathcal E,\
 {\forall\, k\in\mathcal K}.
 \label{eq:sub_bounds}
\end{align}
\end{subequations}
The objective~\eqref{eq:sub_obj} minimizes the probability-weighted dispatch cost plus a penalty $\kappa$ on the thermal-violation slack 
$\xi_{\ell,t}^{\omega,k}$ to preserve feasibility using optimality cuts. Note that the co-located term $c_{\mathrm{cogen}}^{O}p_t^{\mathrm{cogen}}$ is constant within the subproblem, since
$p_t^{\mathrm{cogen}}$ is fixed by the master problem's $\bar{x}_{\mathrm{cogen}}$ (see~\eqref{eq:local_availability}) and the unit is operated at its
commissioned capacity. 

Constraint~\eqref{eq:balance} enforces nodal power balance at every bus under every
contingency or intact network state. Here $A_{i\ell}$ is $+1$ ($-1$) if $i$ is the sending (receiving) bus for line $\ell$, and $0$ elsewhere. At the data center bus the net grid draw 
$L_t-p_t^{\mathrm{cogen}}-\bar{\rho}_t-r_t^{\omega,k}$, as defined in~\eqref{eq:grid_draw}. Constraint~\eqref{eq:physics} enforces the DC flow relation: for an in-service branch, parameter $s_\ell^k=1$ recovers
$P_\ell=b_\ell(\theta_i-\theta_j)$ exactly, whereas for an outaged branch, $s_\ell^k=0$
decouples the flow from the angle variables and omits the flow equation. Constraint~\eqref{eq:sub_capacity} bounds flows on intact lines by the baseline rating $\bar p_\ell$
plus the \emph{available} expansion $\hat x_{\ell,t}$ (see~\eqref{eq:available_expansion}) and a slack. Constraint~\eqref{eq:recourse} confines generator re-dispatch during contingencies 
to within $\pm\delta_{\mathrm r}$ of the dispatch $p_{g,t}^{\omega,0}$ in the intact network for the same load scenario. Constraint~\eqref{eq:curt_limit} ensures that the combined reduction from planning
curtailment and backup dispatch does not exceed the conditional-firm load
$L_t-p_t^{\mathrm{cogen}}$, which simultaneously prohibits net export, while
\eqref{eq:op_limit} caps backup dispatch by its installed capacity. Constraint~\eqref{eq:backup_no_normal} limits backup dispatch to peak-load or outage states by excluding it from the intact network state with nominal load.
Finally, \eqref{eq:slack} fixes the
reference angle in every state and \eqref{eq:sub_bounds} states the remaining bounds.

For fixed conservatism parameter $\alpha$, the subproblem is a linear program. 
\subsection{Benders Cuts and Solution Procedure}
\label{sec:benders}
Fixing the investments and $\rho_t$ decouples the dispatch problems across
$(t,\omega)$. This enables a Bender's decomposition \cite{benders1962} based approach to solving the full two-stage (master and subproblem) optimization. At iteration $j$, let $\bar z^j$ denote the candidate master solution. Let $v_{t,\omega}^j\in\partial Q_t^\omega(\bar z^j)$ denote a sub-gradient obtained from the subproblem dual solution. Then we use the following cut in the master problem (see \eqref{eq:master_cuts}),
\begin{equation}
\eta_t^\omega\geq Q_t^\omega(\bar{z}^j)
+(v_{t,\omega}^j)^\top(z-\bar{z}^j).
\label{eq:benders_cut}
\end{equation}
Each master optimum $LB^{j}$ is a lower bound on the optimal planning cost, since the cuts underestimate $Q_t^\omega$. Evaluating all subproblems at the master solution $z^{j}$ gives the total cost $UB^{j}$, which is an upper bound. The procedure iterates until $(UB-LB)/UB$ falls below a tolerance. Algorithm~\ref{alg:benders} states the procedure

\begin{algorithm}[!t]
\caption{Benders Solution of Planning Model}
\label{alg:benders}
\begin{algorithmic}[1]
\State Precompute $f_\alpha$, availability indicators, and $\bar X$.
\State Initialize valid recourse lower bounds and $UB=+\infty$.
\Repeat
\State Solve the master; record solution $\bar{z}^j$ and bound $LB^j$.
\For{each $(t,\omega)$}
\State Solve the SCOPF at $\bar{z}^j$.
\State Obtain $Q_t^\omega$, dual sensitivities, and slacks.
\State Add supporting cut~\eqref{eq:benders_cut}.
\EndFor
\State Evaluate the full objective and update the incumbent $UB^j$.
\Until{the bound gap meets tolerance}
\State Check all thermal slacks in the retained plan.
\end{algorithmic}
\end{algorithm}

Note that the implementation uses penalized thermal slacks to avoid thermal infeasibility cuts. Assuming feasible, bounded subproblems and valid Benders cuts, the master lower bound and incumbent upper bound converge to the global optimal value.

\section{Case Study Setup}
\label{sec:setup}
\subsection{Network and Operating Conditions}
\label{sec:test_system}
\begin{figure}[!ht]
\centering
\includegraphics[width=.5\columnwidth]{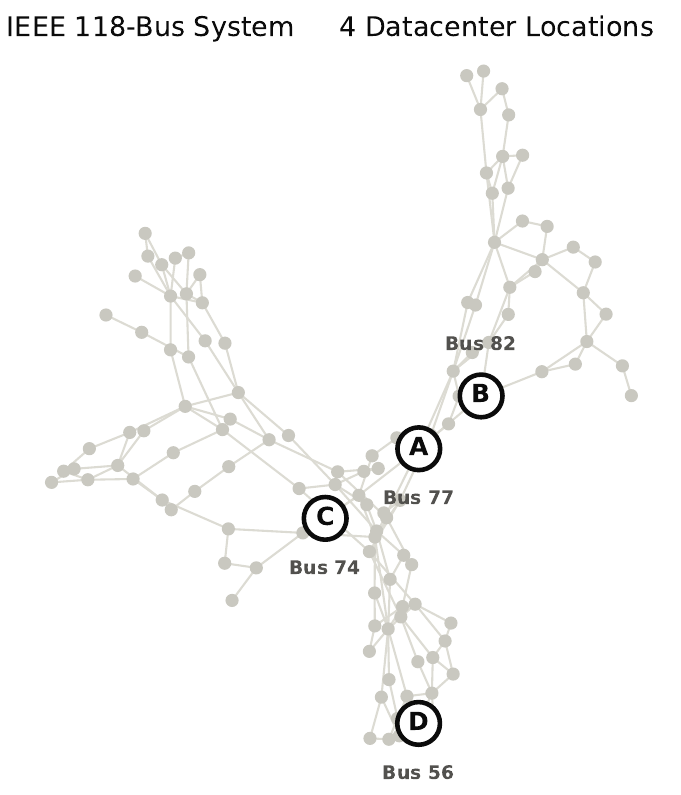}
\caption{Locations of four illustrative connection buses for a delay aware and flexible data center connection}
\label{fig:bustopology}
\end{figure}
We use a modified IEEE~118-bus system from~\cite{huang2022deepopfv}, with 118 buses, 186 branches, and 54 generators, depicted in Fig.~\ref{fig:bustopology}. In the modified case, we apply thermal upgrades to lines and multiple generation capacities by 1.5 so that the existing demand can be served in the nominal and peak states under screened contingencies. This ensures that follow-up reinforcements are attributable to the new load and not pre-existing deficiencies. We consider a data center request of 500~MW at a candidate bus~82, which is assumed to be ready in year~2. Later we consider the impact of location by considering three alternate buses as the datacenter site. Existing load and generation capacities are otherwise held constant over the planning horizon, though our framework naturally extends to known growth in existing loads. A summary of the sensitivity studies and alternative cases is given in Appendix~\ref{appdx:experiments}.

For the interconnection study, two grid-demand scenarios are used: nominal demand with weight $\pi_\omega =0.98$, and peak demand (nominal multiplied by 1.8) with weight $\pi_\omega =0.02$. This represents an average-to-peak load factor near 0.55, where the peak-state is reflected in $2\%$ of the time. This is roughly equal to $100–200$ hours per year, during which demand
exceeds 90\% of the annual peak load~\cite{camus2025,eia_electric2024}. We tested a light-load scenario but did not observe any binding on the investment decisions and hence omitted it. For each demand scenario, we consider the contingency set to comprise of the intact case and individual outages at the ten highest-rated non-bridge lines. Sensitivity with an increasing number of contingencies are reported in Appendix \ref{sec:size_contingency}. Sensitivity with an increasing number of contingencies are reported in Appendix \ref{sec:size_contingency}. Removing a bridge would disconnect the benchmark, so those outages are excluded from this study. Corrective generator redispatch is limited to $\pm20\%$ of the corresponding base-state output. The total frequency of contingency cases is taken as $\pi_\text{out}=0.20$, distributed uniformly among the ten outages. These parameters are highlighted in Table \ref{tab:case_params}.

\begin{table}[!t]
\caption{Baseline Planning and Operating Parameters}
\label{tab:case_params}
\centering
\small
\begin{tabular}{@{}p{0.46\columnwidth}p{0.48\columnwidth}@{}}
\hline
Parameter&Value\\
\hline
Requested data center demand&500~MW at bus~82\\
Facility readiness&Year~2\\
Simulated years / asset life&10 / 15~years\\
Grid-demand multipliers&1.0 and 1.8 (peak)\\
Frequency of Demand-states &0.98 and 0.02 (peak)\\
Screened outages&10 non-bridge branches\\
Total outage weight&0.20\\
Corrective redispatch&$\pm20\%$ of intact network output\\
Unserved compute cost $c_P$&\$8M/MW-year\\
Co-located generation lead&3~years\\
Backup availability&From year~2\\
Transmission conservatism&$\alpha=0.80$\\
Reference completion time&$T^*(0.80)=7.08$~years\\
Investment-cap presolve&$\bar X=266.5$~MW\\
Discount rate&$n =7\%$\\
\hline
\end{tabular}
\end{table}

\subsection{Technology and Cost Data}
\label{sec:technology}
The baseline on-site resources are simple-cycle gas based co-located generation and diesel generation as backup. A four-hour battery option is also considered in the backup-technology sensitivity. Capital and operating assumptions for these resources are taken from the NREL Annual Technology Baseline, a gas-generation capital-cost reference, and a large-load diesel-generation benchmark~\cite{nrel_atb2024,iea_aeo2025,uta_diesel2025}. Table~\ref{tab:technology_costs} summarizes the assumptions. Gas generation is considered available after three years; backup is assumed to be commissioned within the facility's two-year construction schedule. Gas supply and diesel delivery are assumed to be unconstrained.

Transmission line investment costs depend on estimated line length and derived from the MISO MTEP24 construction-cost guide~\cite{miso_mtep24_cost2024} and characteristic network parameters from~\cite{birchfield2018building}. A representative 138~kV overhead line cost of \$2M/mile and a reference capacity of 223~MW give approximately \$8969/MW-mile, rounded to \$9000/MW-mile in the planning model. For branch reactance $X_\ell$ in per unit, estimated length is $X_\ell/0.004$ miles, and
\begin{equation}
c_\ell\simeq 9000\,\frac{X_\ell}{0.004}
\quad\text{\$/MW}.
\label{eq:transmission_cost}
\end{equation}
Note that our capacity-expansion cost is continuous and does not represent discrete construction packages or detailed corridor-specific engineering costs.

\begin{table}[!ht]
\caption{On-site Resource Cost Assumptions}
\label{tab:technology_costs}
\centering
\footnotesize
\setlength{\tabcolsep}{3pt}
\renewcommand{\arraystretch}{1.15}
\begin{tabular}{@{}p{0.44\columnwidth}rrr@{}}
\hline
Technology
& \shortstack{Capital\\(\$/kW)}
& \shortstack{Fixed O\&M\\(\$/kW-year)}
& \shortstack{Operating\\(\$/MWh)} \\
\hline
Colocated gas generator~\cite{iea_aeo2025,nrel_atb2024}
& 1600 & 25.7 & 50.7 \\
Diesel backup~\cite{uta_diesel2025}
& 1035 & 13.0 & 206 \\
Four-hour battery backup~\cite{nrel_atb2024}
& 1711 & 38.8 & 61 \\
Deferred datacenter load$^{a}$~\cite{liu2026watts}
& -- & -- & 183 \\
\hline
\multicolumn{4}{@{}p{\columnwidth}@{}}{\scriptsize
$^{a}$Tardiness penalty on deferred (but completed) compute: 5\% of the
value of unserved compute (\$913/MWh) per hour of delay, over a 4-hour deferral window.
Ranges from \$23 to \$342/MWh across the curtailment-cost sensitivity
(\$1--15M/MW-yr).}
\end{tabular}
\par\smallskip
\begin{minipage}{\columnwidth}
\scriptsize{
Gas operating cost includes fuel and variable O\&M.
Diesel uses the upper-end turnkey capital and operating estimates.
Battery operating cost approximates charging energy at
\$53.8/MWh divided by 88\% round-trip efficiency.
Fixed O\&M is charged on commissioned on-site capacity.}
\end{minipage}
\end{table}
Unserved computing value due to deferred facility operation is taken as \$8M/MW-year, approximately \$913/MWh when divided by 8760 annual hours, following~\cite{camus2025}. Because its magnitude depends on workload composition and commercial conditions, we carry out a sensitivity study where we vary it from \$1M to \$15M/MW-year. We also vary the owners transmission connection conservatism $\alpha$ from 0.10 to 0.95, and the on-site-generation lead time. All comparisons use the financial convention in~\eqref{eq:capital_weight}--\eqref{eq:operating_weight}.
\begin{figure*}[!tb]
\centering
\subfloat[Facility supply and deferred operation.]{%
\includegraphics[width=0.6\textwidth]{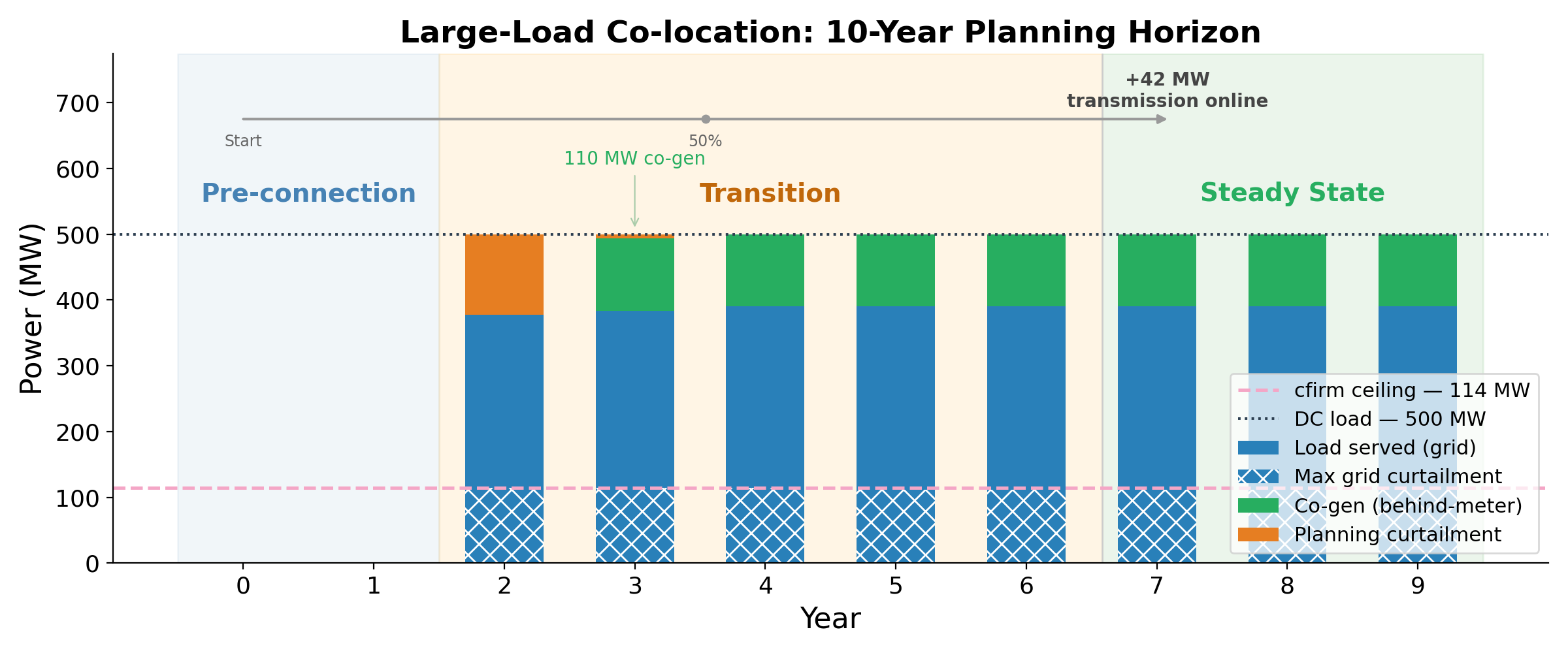}
\label{fig:baselineplanning}}
\hfill
\subfloat[Backup utilization.]{%
\includegraphics[width=0.38\textwidth]{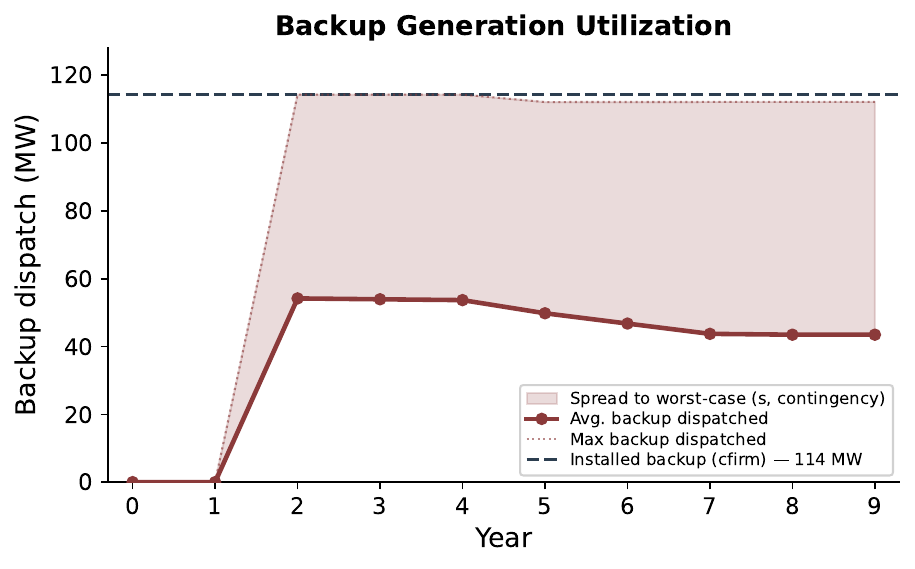}
\label{fig:baselinebackup}}
\caption{Baseline investment and operating trajectory for a 500~MW data center ready in year~2. The co-located and conditional-firm resources permit full operation by year~4, before the transmission package is fully commissioned.}
\label{fig:baseline}
\end{figure*}
\subsection{Backup-Technology Extension}
\label{sec:backup_extension}
We consider two extensions of our formulation with respect to back-up technology. In the first setting, we consider the case with dual back-ups comprising of both diesel and four-hour battery storage. Battery backup is represented here by maximum available power $x_{\mathrm B}$, in Table.~\ref{tab:technology_costs}, with its four-hour duration assumed sufficient for the duration of interruption events. To understand impact on investments, we add a carbon price $\lambda_C$ to the dispatch costs with varying emission factors $e_{\mathrm d}=0.75$~tCO$_2$/MWh for diesel combustion and $e_{\mathrm B}=0.44$~tCO$_2$/MWh for battery charging~\cite{epa_ghgfactorshub,epa_egrid2021}. 

In the second setting, a fraction $f$ (up to $15\%$) of the data center load is considered as flexible and deferrable by up to four hours, providing a secondary backup option. The associated operating cost, reported in Table~\ref{tab:technology_costs}, comprises the energy cost and the cost of deferred computing service. We assume that workload deferral requires advance notice and therefore make it available only during forecastable peak-load periods. Diesel backup covers unanticipated interruptions caused by line contingencies during normal loading.

\section{Numerical Results}
\label{sec:results}
\subsection{Baseline Investment and Connection Schedule}
\label{sec:baseline}
Fig.~\ref{fig:baselineplanning} shows the baseline supply trajectory for the datacenter at bus 82, where the grid connection is completed over a 7.08~years (conservatism parameter $\alpha=0.80$). The facility is nearly fully served in year~3 and reaches full operation by year~4. Full operation with zero curtailment ($\rho_t=0$) uses both grid and on-site supply. The selected investment package in this case contains approximately 44.6~MW of transmission capacity additions, 109.6~MW of co-located generation, and 112.3~MW of backup. The latter is about 22\% of the facility's requested load. The total added resource capacity reaches the 266.5~MW budget ($\bar X$ in \eqref{eq:master_cap}) derived from an non-delayed investment plan. 

Despite reaching full operation under normal conditions by year~4, the dispatch of back-up power remains elevated until the grid connection is completed in year~7. Fig.~\ref{fig:baselinebackup} shows backup deployment throughout the simulation. Average deployment declines as more transmission capacity becomes available. However, backup dispatch does not stop after the transmission construction as conditional-firm service remains part of the long-run operations and is not solely an interim arrangement to be removed once construction ends. Later, in Section \ref{sec:back-up choices} we will discuss the impact of using battery-storage and flexible computing as alternative back-up sources and compare their costs against the baseline case with diesel based back-up.

\subsection{Value of Unserved Compute}
\label{sec:curtailment_results}
Fig.~\ref{fig:mixcurtcost} varies the unserved-compute cost $c_P$ while holding the conservatism parameter $\alpha$ at its baseline value. At low opportunity cost, waiting for transmission is relatively inexpensive, and the optimized plan relies more heavily on grid reinforcement. As $c_P$ rises, transmission additions decline and co-located generation investment increases. The higher on-site capital and operating costs are offset by serving valuable computing capacity earlier. The timeline for energization reduces to 3 years from 7 years as $c_P$ increases from \$1M/MW-year to \$15M/MW-year, which supports the central hypothesis: the higher the opportunity cost the developer places on unserved service, the more the economics favor faster energization using on-site resources over cost-minimal transmission expansion. Backup capacity remains comparatively stable versus $c_P$. As it supplies a role that is activated in stressed states, the main response to a higher value of early operation is substitution between slow transmission and faster co-located generation.

\subsection{Developer conservatism for transmission delay}
\label{sec:confidence_results}
\begin{figure*}[!t]
\centering
\subfloat[]{%
 \includegraphics[width=0.48\textwidth]
 {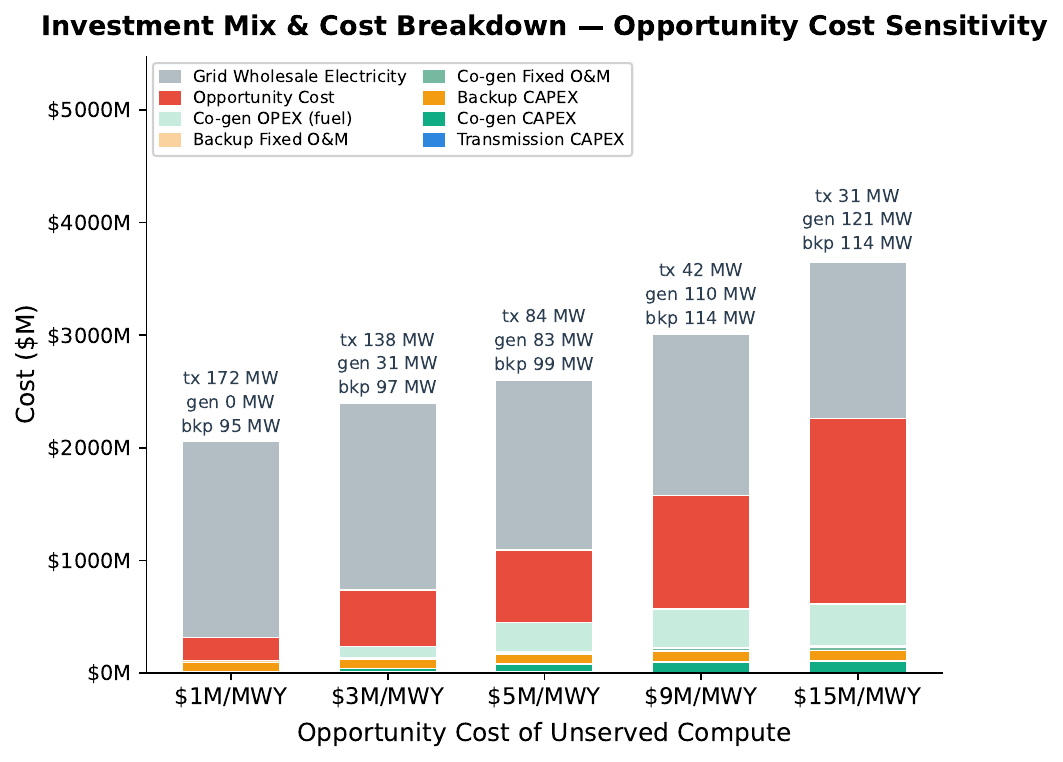}
 \label{fig:mixcurtcost}
}
\hfill
\subfloat[]{%
 \includegraphics[width=0.48\textwidth]
 {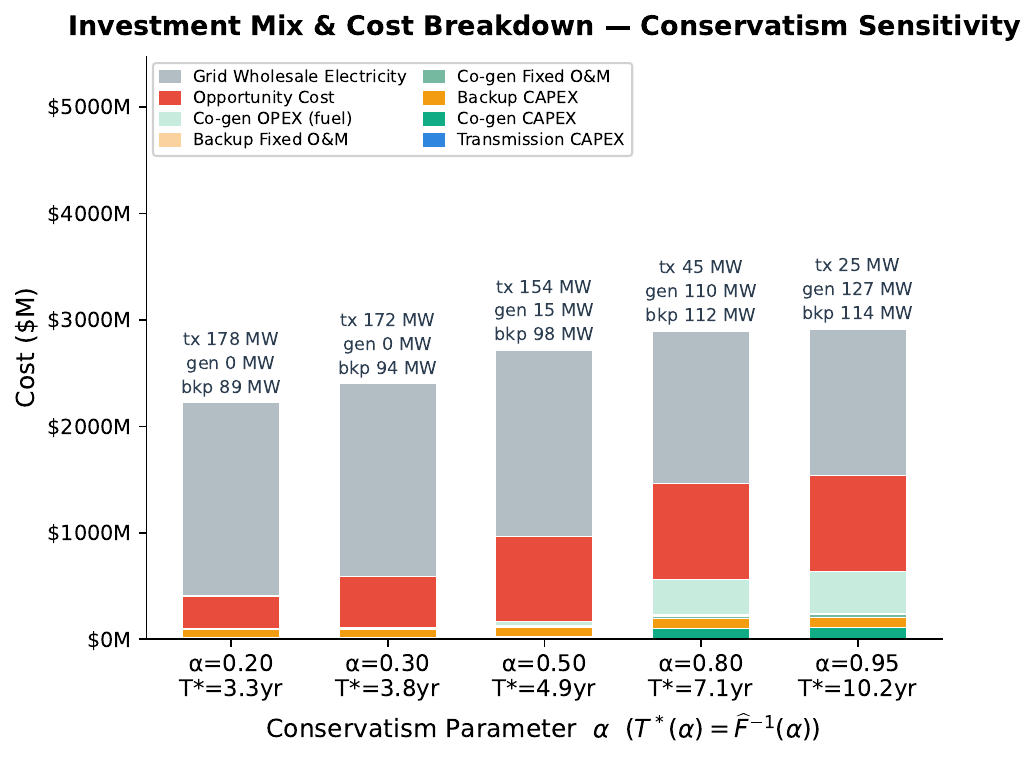}
 \label{fig:mixrisk}
}
\caption{Trend in Investment and operational cost mix:
(a) As the opportunity cost of unserved compute $c_P$
increases at $\alpha=0.80$, faster on-site generation
replaces transmission, advancing full operation from
year~7 to year~3.
(b) As developer's conservatism $\alpha$ for transmission completion increases, co-located generation enters when $T^*$ approaches
five years, reducing dependence on delayed network capacity.}
\label{fig:mix_sensitivities}
\end{figure*}

Fig.~\ref{fig:mixrisk} varies the developer's completion-time conservatism parameter $\alpha$ while keeping $c_P$ at its base value. Low conservatism corresponds to assuming a short transmission build-up timeline and favors a transmission-dependent plan. Our results show that co-located generation begins to enter the mix as the assumed time to connect approaches five years. A three-year on-site-generation project reduces the cost of unserved compute sufficiently to offset its higher investment and operating costs.

The total modeled cost increases from approximately \$2.15B at $\alpha=0.10$ to \$2.85B at $\alpha=0.95$. However, the time to full energization is non-monotonic, first increasing with $\alpha$, then decreasing as co-located generation is substituted for transmission capacity. At higher $\alpha$, the fact that co-located generation is available after just 3 years is sufficiently attractive to justify this substitution and the time to full energization falls. The peak in waiting time is therefore a consequence of technology costs and time to deployment. The backup capacity increases with $\alpha$ but remains within a narrower range. 

The sensitivity of the results to the value or compute and developer conservatism are two key drivers of the investment choice. Their joint impact on the portfolio is depicted in Appendix \ref{appdx:heatmap}. 

\subsection{Portfolio Performance under Realized Transmission Delays}
\label{sec:oos_results}
Fig.~\ref{fig:mixrisk} reports planned costs when transmission delivery follows the schedule associated with the developer's planning conservatism parameter, $\alpha$. We now examine how these investment plans perform when actual delivery differs from that schedule. Holding each investment package fixed, we reevaluate operational costs assuming the grid connection is delivered one, two, or three years earlier or later than the developer originally assumed. These delivery shifts, $\delta$, are deterministic stress cases with no assigned occurrence probabilities.

\begin{figure}[!hb]
\centering
\includegraphics[width=.95\columnwidth]{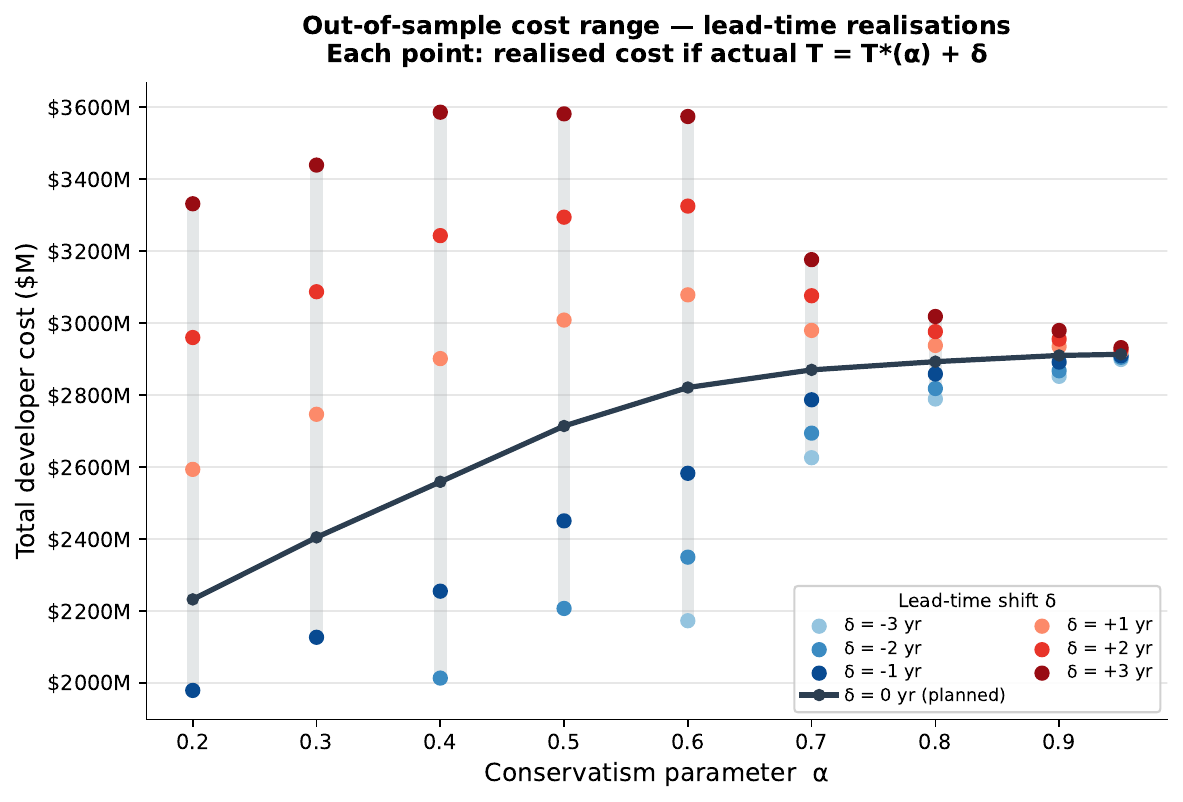}
\caption{Realized total cost under shifted transmission delivery. Investment decisions are fixed at the reference plan for each value of planning conservatism $\alpha$, while operating decisions are reevaluated under the modified delivery schedule.}
\label{fig:oos_cost}
\end{figure}

Fig.~\ref{fig:oos_cost} shows that plans with low planning conservatism (risk-seeking) are particularly sensitive to delivery delays ($\delta>0$). In these cases, under investment in on-site generation results in substantial unserved compute and associated costs. Plans with higher conservatism (risk-averse) are less sensitive because they already rely more heavily on on-site supply, reducing the computing service lost when transmission fails to materialize. Fig.~\ref{fig:oos_cost} shows the change in absolute cost, which rises then falls as a function of $\alpha$ for the three-year adverse delay because the $\delta=0$ cost also increases. However, the relative change in cost falls with increasing $\alpha$. With $\delta=3$, the relative cost falls from 150\% to 110\% as $\alpha$ increases from 0.2 to 0.7.

Fig.~\ref{fig:oos_cost} also shows that the benefits of earlier grid connections are substantially smaller than the additional costs imposed by delays. This is partly due to early delivery being capped by the assumed schedule, but also the fact that investments cannot be changed in response to the altered connection schedule. Early connection never reduces costs by more than 50\% and the relative reduction also decreases monotonically with increasing $\alpha$.

These results demonstrate the importance of evaluating expected portfolio outcomes alongside their absolute exposure to adverse delivery schedules. Selecting a portfolio solely by reference cost or assessing its resilience solely through relative cost increases, may obscure this trade-off. Extensions of Problem \ref{eq:master}-\ref{eq:subproblem} to incorporate worst-case or probabilistic cost models under adverse delivery schedules are discussed in Section~\ref{sec:discussion}.

\subsection{Co-Located Generation Lead Time}
\label{sec:cogen_results}
In this section, we discuss how variations in lead time $L_{\mathrm{cogen}}$ for co-located generation impacts the portfolio and costs. We hold the transmission conservatism $\alpha$ and unserved-compute cost $c_P$ fixed and vary $L_{\mathrm{cogen}}$ from 2 to 5 years. Across the tested lead times, co-located capacity falls from about 129~MW to zero, while transmission additions rise from about 34~MW to 162~MW. Backup remains near 100--114~MW. The change is especially sharp between three and four years, beyond which co-located generation largely disappears. The finding demonstrates that the economic advantage of co-located generation depends on commissioning it before enough transmission capacity is available. A longer turbine procurement or permitting schedule can remove that advantage without any change in fuel cost. 

\begin{figure}[!bt]
\centering
\includegraphics[width=\columnwidth]{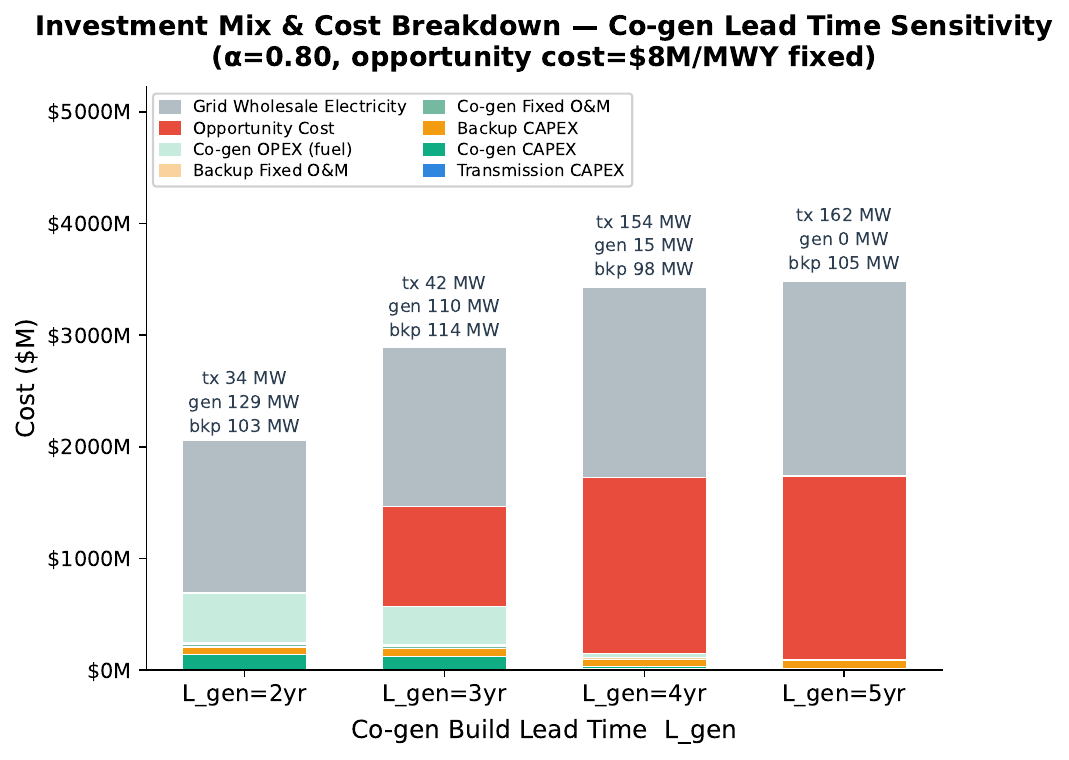}
\caption{Investment mix and cost sensitivity to co-located generation lead time at the baseline conservatism and unserved-compute cost.}
\label{fig:mixcogenleadtime}
\end{figure}

\subsection{Back-up choice extensions}
\label{sec:back-up choices}
\begin{figure}[!t]
\centering
\includegraphics[width=\columnwidth]{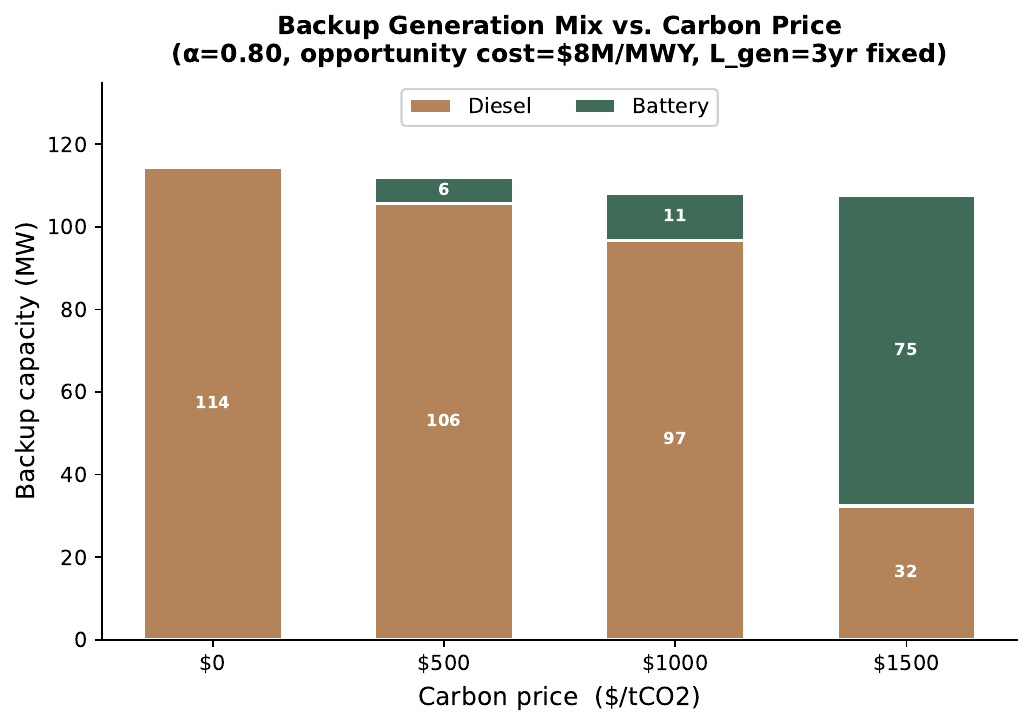}
\caption{Diesel and battery backup capacities as a function of the assumed carbon price, with technology-specific operating emission factors held fixed.}
\label{fig:carbonsweep}
\end{figure}

\textbf{Battery:} In the baseline case, diesel generation is used for the conditional-firm backup requirement. We now simulate a dual back-up set-up with both diesel and battery storage, as described in Section \ref{sec:backup_extension}. Given the other assumptions, the optimal portfolio would only include diesel backup. A carbon price must be added for batteries to be included. Fig.~\ref{fig:carbonsweep} presents optimal back-up investment with a carbon price added to the operating cost, and resource specific emission factors. While the total back-up investment remains in a relatively narrow band, battery investment grows at extremely high carbon prices. At zero carbon price, the selected backup consists of 114~MW of diesel, reflecting its capital-cost advantage over battery storage. Diesel remains dominant until between \$1000/tCO$_2$ and \$1500/tCO$_2$, at which point the mix shifts sharply toward batteries. While current carbon prices are insufficient for batteries to displace diesel backup, our results will change if batteries were allowed to operate outside of stressed operating states, particularly if they can be charged during periods of low prices. Diesel backup is less likely to operate continuously due to their high cost of fuel.

\begin{figure}[!ht]
\centering
\includegraphics[width=\columnwidth]{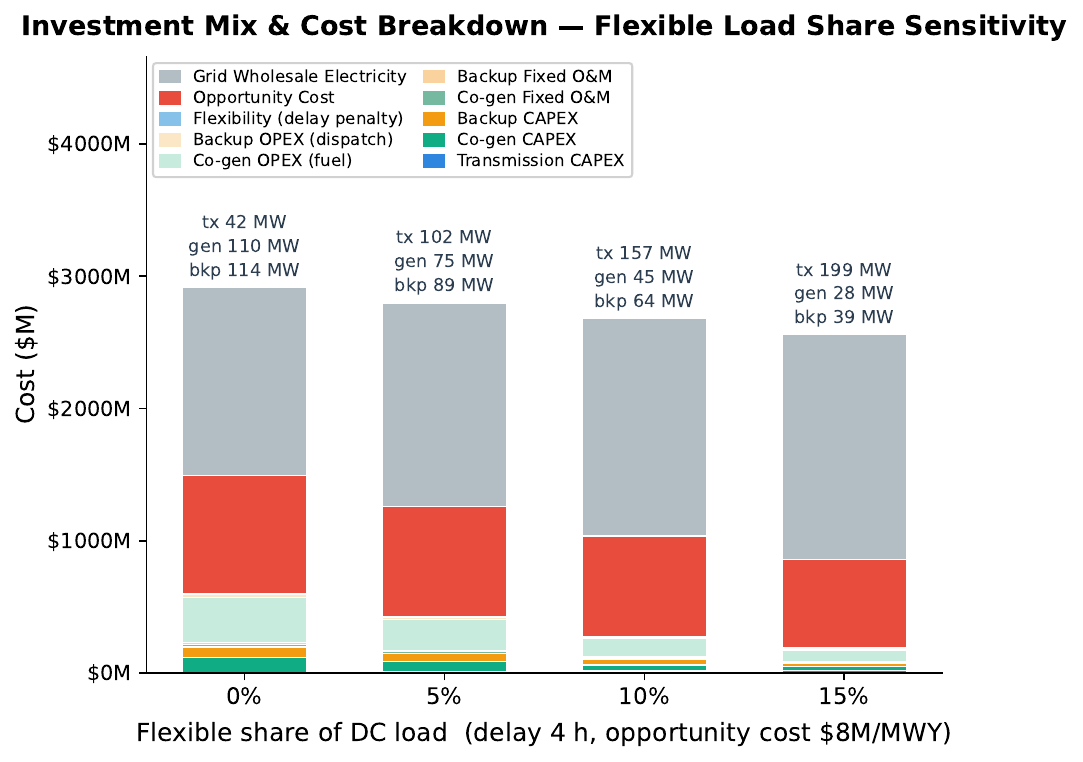}
\caption{Investment mix and total developer cost for flexible (deferrable) data center workload in percentage of total load.}
\label{fig:flexiblesweep}
\end{figure}

\textbf{Flexible workloads:} Fig.~\ref{fig:flexiblesweep} examines the impact of allowing a fraction $f$ of the compute load to be deferred by up to four hours, providing a backup alternative during forecastable peak-load periods as described in Section \ref{sec:backup_extension} and Table \ref{tab:technology_costs}. As $f$ increases from $0$ to $15\%$, diesel backup capacity decreases from approximately $114$ to $39$~MW. This $75$~MW reduction matches the maximum flexible load available from the $500$~MW facility. Co-located generation also decreases from $110$ to $28$~MW, while transmission additions increase from $42$ to $199$~MW. Thus, workload flexibility substitutes for peak-period backup and shifts the preferred supply portfolio significantly toward grid electricity and away from continuously operated on-site generation. Diesel backup remains necessary for unanticipated contingencies during normal loading, when workload deferral is unavailable because it requires advance notice.

Note that in Fig.~\ref{fig:carbonsweep} and \ref{fig:flexiblesweep}, it is assumed that the transmission capacity is sufficient at the datacenter location to charge the battery or serve the deferred flexible load during the off-peak period.

\subsection{Dependence on the Connection Bus}
\label{sec:location_results}
\begin{figure}[!t]
\centering
\includegraphics[width=\columnwidth]{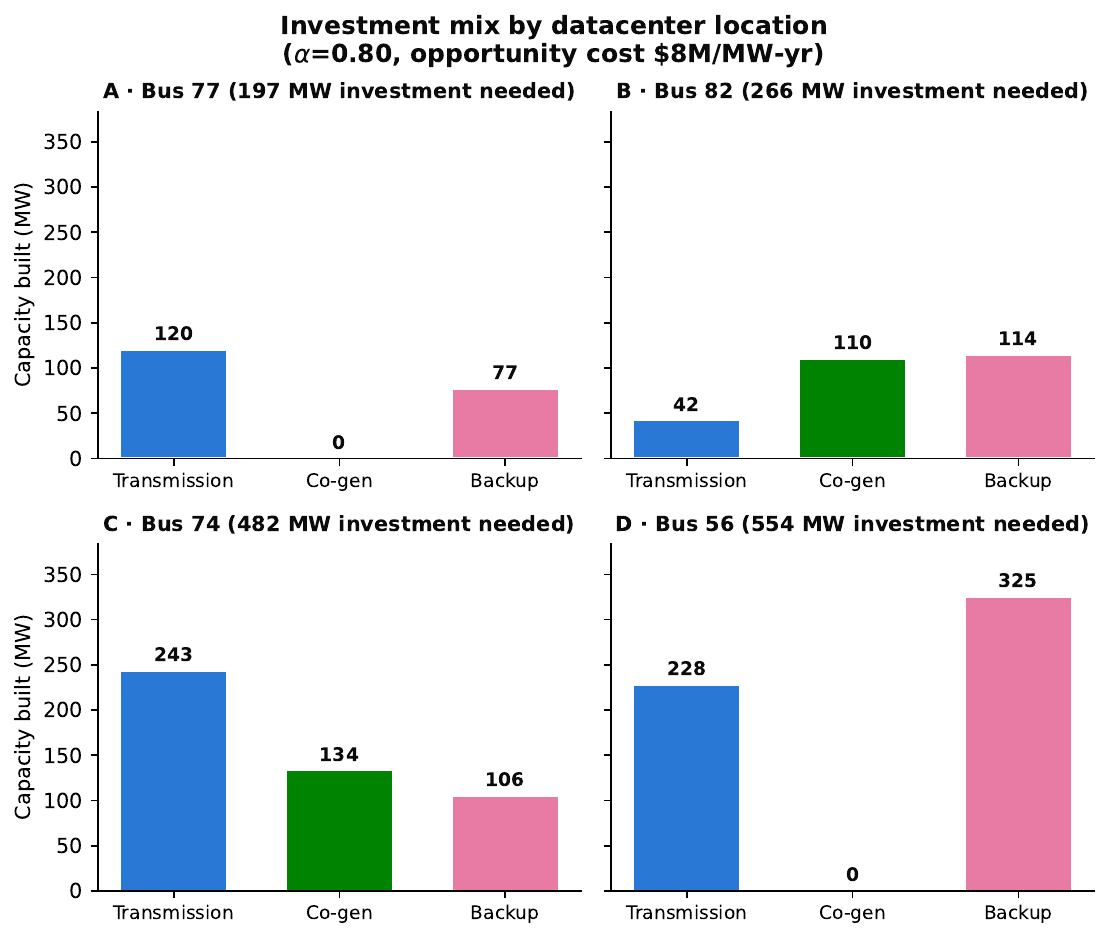}
\caption{Investment for four illustrative connection buses under the baseline economic and conservatism assumptions.}
\label{fig:buslocation}
\end{figure}

Both the required total investment and its technology composition depend strongly on the connection point. Fig.~\ref{fig:buslocation} compares the baseline bus~82 with buses~77, 74, and 56 under the same conservatism and opportunity-cost assumptions. The pre-solve budget is recalculated for each site, so this comparison changes the physical network requirement as well as the resources selected within that requirement.

Bus~56 has the largest selected backup capacity, approximately
325~MW, yet reaches full operation in year~2 without any co-located generation. This implies that existing network capacity and the
reinforcement available by year~2 can supply the full 500~MW
under nominal-load, intact-network conditions. The large backup capacity supports operation during peak-load and contingency states, under
conditional-firm access. Subsequent completed reinforcement reduces reliance on backup but does not imply later energization.

\section{Discussion of Modeling Scope}
\label{sec:discussion}
Our modeling framework supports developer investment planning for conditionally-firm interconnections using DC power flow, representative demand conditions, and a selection of the top non-islanding N-1 line outages. A complete interconnection study would require AC and system-wide dynamic assessments and broader contingency coverage, including higher-order contingencies and on-site protection failures \cite{ko2026wide}. 

We use completion times of generation and storage interconnection projects as a proxy for transmission reinforcement serving large loads. Future work will consider capacity-dependent completion times, discrete commissioning stages, and construction dependencies among upgrades sharing equipment, or outage windows. Our framework can be immediately extended to scenario-based stochastic and robust settings to represent multiple possible delivery trajectories. 

Our formulation also assumes that transmission reinforcement by the grid operator will be optimized while accounting for construction delays. The capacity budget $\bar X$ in~\eqref{eq:master_cap} ensures that this does not lead to overbuilding of transmission. An alternative formulation would let the grid operator determine reinforcement solely from the developer's requested firm and flexible service levels, without considering
delays. Delayed availability would then enter the overall optimization problem through evaluation of the corresponding dispatch and unserved compute
costs. 

Finally, the present study fixes the facility's location and target demand. While spatial flexibility among multiple datacenters, planned generator interconnections, and staged demand growth are not explicitly modeled, the framework can readily accommodate these extensions through workload-allocation
decisions, revised injection constraints, and time-varying demand
profiles. Further extensions related to reliability include local-resource outages and market participation by back-up resources, subject to the resources' interconnection obligations.

\section{Conclusion}
\label{sec:conclusion}
We developed a multi-period optimization framework for datacenter developers that coordinates grid transmission reinforcement, continuously operated co-located generation, and backup under a conditional-firm data center interconnection. Our two-stage framework using contingency-constrained optimal power flow operations is novel as it explicitly models the impact of construction delays and value of unserved compute on operating costs, and consequently on the selection of the optimal portfolio.

For the 500~MW datacenter on a modified IEEE~118-bus case, the baseline optimal portfolio reaches full computing operation by year~4 despite a 7.08-year reference transmission completion horizon. Higher unserved compute costs and more risk-averse estimates of transmission connection times shift the portfolio toward on-site generation. This leads to quicker energization but increases costs overall. The investment in back-up resources remains comparatively stable. A developer who is willing to bet on a faster grid connection could choose a portfolio which reduces their costs by 25\% if it is delivered on schedule, but takes on more risk exposure to delays. A 3-year delay could increase the projects costs by $50\%$. The location sensitivity further show that both peak and contingency based constraints vary significantly across the grid and leads to varying investments in back-up or co-located generation resources.

These findings support treating flexible grid access, local supply, and infrastructure timing together under joint investment planning decision. Extending the analysis to project-specific delay data, chronological resource dispatch, detailed network security, and a physically grounded construction model would strengthen its use for an actual interconnection agreement.

\bibliographystyle{IEEEtran}
\bibliography{mainbib} 

@string{arXiv="arXiv Technical Report"}

@techreport{ercot2025_llis,
  title        = {Large Load Interconnection Process: Questions and Answers},
  author       = {{ERCOT}},
  institution  = {Electric Reliability Council of Texas},
  year         = {2025},
  month        = {December},
  url          = {https://www.ercot.com/files/docs/2025/12/24/Large-Load-Interconnection-Process-Q-A.pdf}
}

@techreport{lbnl_queue_2025,
  author      = {Rand, Joseph and Gorman, Will and Millstein, Dev and Wiser, Ryan},
  title       = {Queued Up: Characteristics of Power Plants Seeking Transmission
                 Interconnection As of the End of 2024},
  institution = {Lawrence Berkeley National Laboratory},
  year        = {2025},
  type        = {Technical Report},
  address     = {Berkeley, CA},
  note        = {Data file: \texttt{LBNL\_Ix\_Queue\_Data\_File\_thru2025.xlsx},
                 available at \url{https://emp.lbl.gov/queues}}
}

@techreport{shehabi2024,
  author      = {Shehabi, Arman and Smith, Sarah and Hubbard, Alan and Newkirk, Austin
                 and Lei, Nina and Siddiqui, Bilal and Holecek, Mira and Masanet, Eric
                 and Koomey, Jonathan and Sartor, Dale},
  title       = {2024 {United States} Data Center Energy Usage Report},
  institution = {Lawrence Berkeley National Laboratory},
  year        = {2024},
  type        = {Technical Report},
  address     = {Berkeley, CA}
}

@techreport{doe2023ntn,
  author      = {{U.S. Department of Energy}},
  title       = {National Transmission Needs Study},
  institution = {U.S. Department of Energy, Office of Electricity},
  year        = {2023},
  url         = {https://www.energy.gov/sites/default/files/2023-10/National-Transmission-Needs-Study_2023.pdf}
}

@article{camus2025,
  author  = {Brancucci, Carlo and Cutler, Dylan and Elgqvist, Emma and Jenkins, Jesse
             and Case, Nathan and Burger, Scott and Brisley, Steven and Kenyon, Wallace
             and Frazier, Will and Ricks, Wilson},
  title   = {Flexible Data Centers: A Faster, More Affordable Path to Power},
  journal = {Camus Energy},
  year    = {2025},
  note    = {Collaborative analysis with Princeton ZERO Lab and encoord}
}

@techreport{Norris2025,
  author      = {Norris, Tyler H. and Profeta, Tim and Patino-Echeverri, Dalia
                 and Cowie-Haskell, Adam},
  title       = {Rethinking Load Growth: Assessing the Potential for Integration
                 of Large Flexible Loads in {US} Power Systems},
  institution = {Nicholas Institute for Energy, Environment \& Sustainability,
                 Duke University},
  year        = {2025},
  number      = {NI R 25-01},
  address     = {Durham, NC}
}

@article{krishnan2016,
  author  = {Krishnan, Venkat and Ho, Jonathan and Hobbs, Benjamin F. and Liu, Andrew L.
             and McCalley, James D. and Shahidehpour, Mohammad and Zheng, Qipeng Phil},
  title   = {Co-optimization of electricity transmission and generation resources for
             planning and policy analysis: review of concepts and modeling approaches},
  journal = {Energy Systems},
  year    = {2016},
  volume  = {7},
  number  = {2},
  pages   = {297--332},
  doi     = {10.1007/s12667-015-0158-4}
}

@article{zhan2018stochastic,
  title={Stochastic transmission expansion planning considering uncertain dynamic thermal rating of overhead lines},
  author={Zhan, Junpeng and Liu, Weijia and Chung, Chi Y},
  journal={IEEE Transactions on Power Systems},
  volume={34},
  number={1},
  pages={432--443},
  year={2018},
  publisher={IEEE}
}

@misc{arora2025hyperscaler,
  author = {Arora, Chhavi and Sorel, Marc
            and Sachdeva, Pankaj},
  title = {The Next Big Shifts in AI Workloads
           and Hyperscaler Strategies},
  year = {2025},
  month = dec,
  publisher = {McKinsey \& Company},
  url = {https://www.mckinsey.com/industries/technology-media-and-telecommunications/our-insights/the-next-big-shifts-in-ai-workloads-and-hyperscaler-strategies}
}

@techreport{brattle2026interconnection,
  author = {{The Brattle Group}},
  title = {Solutions for Timely Interconnection
           of Large Loads: Enabling Non-Firm
           Transmission Service},
  institution = {The Brattle Group},
  year = {2026},
  month = sep,
  note = {Prepared for Google},
  url = {https://www.brattle.com/insights-events/publications/new-brattle-report-explores-solutions-for-timely-interconnection-of-large-loads/}
}

@misc{ferc2026largeload,
  author       = {{Federal Energy Regulatory Commission}},
  title        = {{FERC Launches Aggressive Targeted Action
                   to Speed Large Load Integration}},
  year         = {2026},
  month        = jun,
  day          = {18},
  publisher    = {Federal Energy Regulatory Commission},
  url          = {https://www.ferc.gov/news-events/news/ferc-launches-aggressive-targeted-action-speed-large-load-integration},
  note         = {Accessed: October 8, 2026}
}

@article{zuluaga2025nodal,
  author  = {Zuluaga, Tomas Valencia and Pang, Simon and Watson, Jean-Paul},
  title   = {Nodal Capacity Expansion Planning with Flexible Large-Scale Load Siting},
  journal = {arXiv preprint arXiv:2510.19781},
  year    = {2025}
}

@misc{ferc1920,
  author = {{Federal Energy Regulatory Commission}},
  title = {Explainer on the Transmission Planning and Cost Allocation Final Rule},
  url = {https://www.ferc.gov/explainer-transmission-planning-and-cost-allocation-final-rule},
  note = {Accessed: Nov. 30, 2026}
}

@article{lee2025canopi,
  title   = {{CANOPI}: Contingency-Aware Nodal Optimal Power Investments with
             High Temporal Resolution},
  author  = {Lee, Thomas and Sun, Andy},
  journal = {arXiv preprint arXiv:2510.03484},
  year    = {2025},
  url     = {https://arxiv.org/abs/2510.03484}
}

@article{benders1962,
  author  = {Benders, J. F.},
  title   = {Partitioning procedures for solving mixed-variables programming problems},
  journal = {Numerische Mathematik},
  year    = {1962},
  volume  = {4},
  number  = {1},
  pages   = {238--252},
  doi     = {10.1007/BF01386316}
}

@techreport{nrel_atb2024,
  author      = {{National Renewable Energy Laboratory}},
  title       = {Annual Technology Baseline 2024},
  institution = {NREL},
  year        = {2024},
  url         = {https://atb.nrel.gov/electricity/2024/index},
  note        = {Moderate scenario, Market case}
}

@techreport{ferc_order2023,
    author      = {{Federal Energy Regulatory Commission}},
    title       = {Improvements to Generator Interconnection Procedures and Agreements},
    institution = {Federal Energy Regulatory Commission},
    year        = {2023},
    number      = {Order No. 2023},
    type        = {Final Rule},
    note        = {Docket No. RM22-14-000, 184 FERC \P\ 61,054},
    url         = {https://www.ferc.gov/media/order-no-2023}
  }

@techreport{eia_electric2024,
    author      = {{U.S. Energy Information Administration}},
    title       = {Electric Power Annual 2024},
    institution = {U.S. Energy Information Administration},
    year        = {2024},
    url         = {https://www.eia.gov/electricity/annual/}
  }

@article{romeo2025nonfirm,
    author  = {Romeo Monterde, Manuel and Alvarez, Erik F. and Valarezo, Orlando},
    title   = {Non-Firm Grid Connections: A Review of Access Types, Mechanisms,
               and Regulatory Frameworks},
    journal = {Current Sustainable/Renewable Energy Reports},
    year    = {2025},
    doi     = {10.1007/s40518-025-00268-7}
  }

@techreport{epa_ghgfactorshub,
  author      = {{US Environmental Protection Agency}},
  title       = {GHG Emission Factors Hub},
  institution = {US EPA},
  year        = {2025},
  note        = {Available: epa.gov/climateleadership/ghg-emission-factors-hub}
}

@techreport{epa_egrid2021,
  author      = {{US Environmental Protection Agency}},
  title       = {eGRID2021 Summary Tables},
  institution = {US EPA},
  year        = {2023},
  note        = {Emissions \& Generation Resource Integrated Database. Available: epa.gov/egrid/summary-data}
}

@techreport{epri2025reconciling,
  author      = {{Electric Power Research Institute (EPRI)}},
  title       = {Reconciling the Value of Grid Interconnection and Speed to Power: Strategies for Powering Data Centers in the AI Era},
  institution = {EPRI},
  year        = {2025},
  month       = nov,
  number      = {3002034260},
  note        = {White paper. Available online: speed2power.epri.com}
}

@techreport{miso_mtep24_cost2024,
  author      = {{Midcontinent Independent System Operator}},
  title       = {Transmission Cost Estimation Guide for {MTEP24}},
  institution = {{MISO}},
  year        = {2024},
  month       = {May},
  url         = {https://cdn.misoenergy.org/20240501\%20PSC\%20Item\%2004\%20MISO\%20Transmission\%20Cost\%20Estimation\%20Guide\%20for\%20MTEP24632680.pdf},
  note        = {Cost estimates in 2023 USD, escalated to 2024 USD at 5\%. Prepared to
                 support MTEP24 (Transmission Expansion Plan) benefit-to-cost
                 calculations.}
}

@inproceedings{birchfield2018building,
  title={Building Synthetic Power Transmission Networks of Many Voltage Levels, Spanning Multiple Areas},
  author={Birchfield, Adam B. and Xu, Ti and Shetye, Komal S. and Overbye, Thomas J.},
  booktitle={Proceedings of the 51st Hawaii International Conference on System Sciences (HICSS)},
  pages={2766--2774},
  year={2018},
  organization={IEEE},
  doi={10.24251/HICSS.2018.349}
}

@misc{khorramfar2026,
  title         = {Optimization Under Uncertainty for Energy Infrastructure Planning:
                   A Synthesis of Methods, Tools, and Open Challenges},
  author        = {Rahman Khorramfar and Aron Brenner and Lara Booth and Ana Rivera
                   and Ruaridh Macdonald and Priya Donti and Saurabh Amin},
  year          = {2026},
  eprint        = {2604.10795},
  archivePrefix = {arXiv},
  primaryClass  = {eess.SY}
}

@techreport{iea_aeo2025,
  author      = {{International Energy Agency}},
  title       = {Projected Costs of Generating Electricity / {AEO} 2025 Capital Cost Survey},
  institution = {IEA},
  year        = {2025},
  note        = {Aeroderivative gas turbine simple-cycle net installed cost.}
}

@misc{uta_diesel2025,
  author       = {{University of Texas Arlington}},
  title        = {Diesel Generators},
  year         = {2025},
  howpublished = {\textit{Powering Large Loads}, Chapter~4. OER Pressbooks},
  url          = {https://uta.pressbooks.pub/poweringlargeloads/chapter/4-diesel-generators/}
}

@article{huang2022deepopfv,
  author  = {Huang, Wanjun and Pan, Xiang and Chen, Minghua and Low, Steven H.},
  title   = {{DeepOPF-V}: Solving {AC-OPF} Problems Efficiently},
  journal = {{IEEE} Transactions on Power Systems},
  year    = {2022},
  volume  = {37},
  number  = {1},
  pages   = {800--803},
  doi     = {10.1109/TPWRS.2021.3114092},
  note    = {Modified IEEE 118-bus case with realistic thermal ratings available at
             \url{https://github.com/wanjunhuang/hwjcode}}
}

@misc{yao2026supplychains,
  author       = {Boyu Yao and Yury Dvorkin},
  title        = {Grid-Supporting Equipment Supply Chains Constrain the Feasible Pace of Power System Expansion},
  howpublished = {arXiv preprint arXiv:2604.18411},
  year         = {2026},
  doi          = {10.48550/arXiv.2604.18411},
  url          = {https://arxiv.org/abs/2604.18411}
}

@misc{liu2026watts,
  author       = {Shaohui Liu and Sungho Shin and Deepjyoti Deka},
  title        = {Watts vs. Bytes: Turning Data Centers into Grid Assets via Storage Compute Co-Optimization},
  howpublished = {arXiv preprint arXiv:2605.16190},
  year         = {2026},
  doi          = {10.48550/arXiv.2605.16190},
  url          = {https://arxiv.org/abs/2605.16190}
}

@misc{khanal2026shift,
  author       = {Saroj Khanal and Geon Roh and Boyu Yao and Abraham Silverman and Dennice Gayme and Charalambos Konstantinou and Jip Kim and Yury Dvorkin},
  title        = {Shift or curtail? How much data-center flexibility is worth depends on the host power grid},
  howpublished = {arXiv preprint arXiv:2608.19622},
  year         = {2026},
  doi          = {10.48550/arXiv.2608.19622},
  url          = {https://arxiv.org/abs/2608.19622}
}

@article{kim2026siting,
  author       = {Dongjoo Kim and Lin Dong and Le Xie},
  title        = {Flexibility-aware framework for efficient planner-initiated siting of data center},
  journal      = {Nature Communications},
  volume       = {17},
  pages        = {6512},
  month        = may,
  year         = {2026},
  doi          = {10.1038/s41467-026-72324-9}
}

@article{minoia2006reference,
  title={Reference transmission network: a game theory approach},
  author={Minoia, Anna and Ernst, Damien and Dicorato, Maria and Trovato, Michele and Ilic, Marija},
  journal={IEEE Transactions on Power Systems},
  volume={21},
  number={1},
  pages={249--259},
  year={2006},
  publisher={IEEE}
}

@article{shortle2013transmission,
  title={Transmission-capacity expansion for minimizing blackout probabilities},
  author={Shortle, John and Rebennack, Steffen and Glover, Fred W},
  journal={IEEE Transactions on Power Systems},
  volume={29},
  number={1},
  pages={43--52},
  year={2013},
  publisher={IEEE}
}

@article{ko2026wide,
  title={Wide-area power system oscillations from large-scale AI workloads},
  author={Ko, Min-Seung and Zhu, Hao},
  journal={IEEE Transactions on Power Systems},
  year={2026},
  publisher={IEEE}
}
\appendices
\section{Impact of budget cap on interconnection plans}
\label{appdx:cap}
Table~\ref{tab:cap_comparison} compares plans for the baseline case (datacenter at bus 82) with and without the budget cap on total construction (see~\eqref{eq:master_cap}). Without this cap, the model replaces the diversified portfolio of 266.5 MW with an oversized 944~MW transmission order. This results from our delivery model delivery of a fraction of the large order. The difference demonstrates that the cap materially shapes the result. 

\begin{table}[!t]
\caption{Effect of the Investment-Cap Heuristic}
\label{tab:cap_comparison}
\centering
\small
\begin{tabular}{lrr}
\hline
Added capacity (MW)&Capped&Uncapped\\
\hline
Transmission&44.6&944\\
Co-located generation&109.6&0\\
Backup&112.3&0\\
Total&266.5&944\\
\hline
\end{tabular}
\end{table}
\section{Joint impact of value of delayed energization and developer conservatism}
\label{appdx:heatmap}
\begin{figure}[!bt]
\centering
\includegraphics[width=0.8\columnwidth]{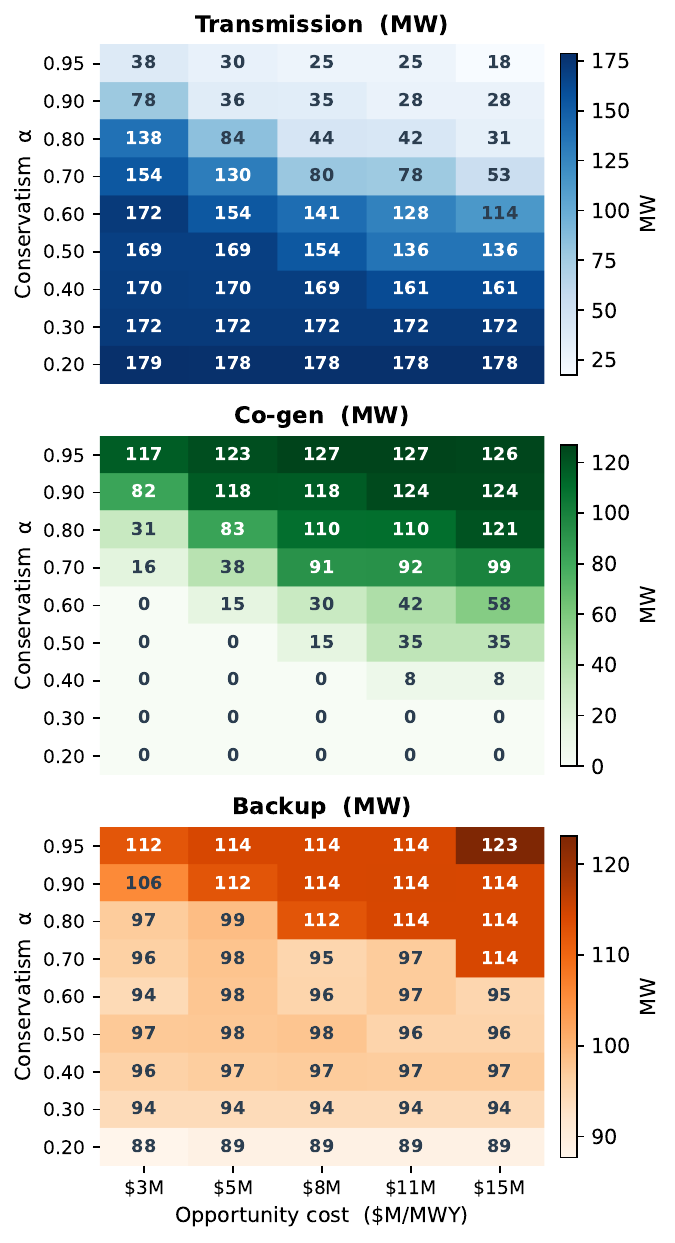}
\caption{Joint sensitivity of the selected transmission, co-located generation, and backup capacities to cost of unserved compute $c_P$ and transmission conservatism $\alpha$.}
\label{fig:heatmap}
\end{figure}

Fig.~\ref{fig:heatmap} reports the joint sweep over $c_P$ and $\alpha$ for the datacenter of 500~MW at a candidate bus~82. Transmission investment is largest when both the value of early operation and the developer's conservatism for delays are low. Co-located generation is concentrated where unserved service is expensive and the assumed transmission build-up duration is long. Backup again varies less, although it increases toward the high-cost, high-conservatism part of the sweep.

\section{Impact of size of contingency set on investment mix}
\label{sec:size_contingency}
\begin{figure}[t]
 \centering
 \includegraphics[width=\columnwidth]{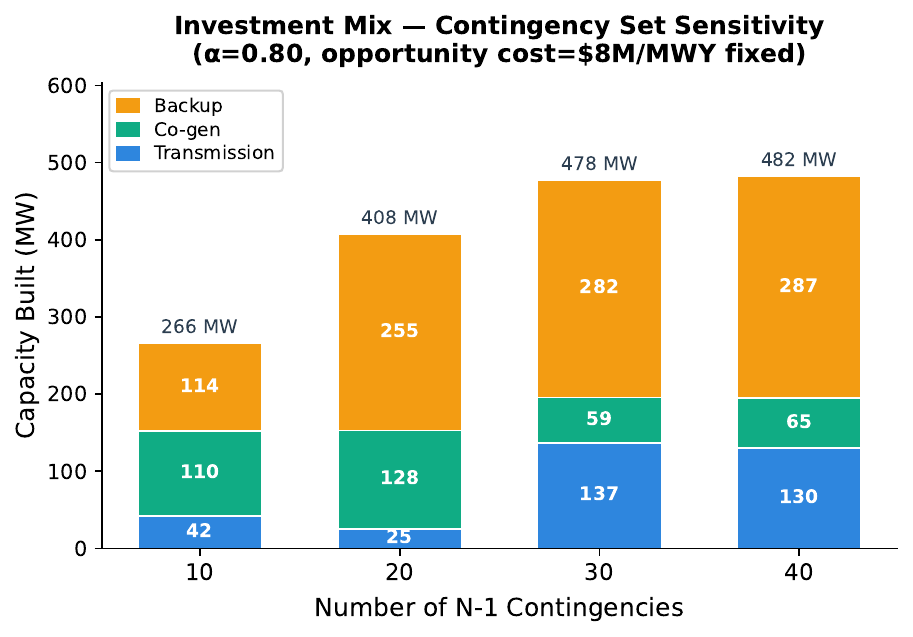}
 \caption{Optimal investment mix (transmission, co-located generation and backup capacity, in MW) as a function of the number of N-1 contingencies considered, for $\alpha = 0.80$ and an opportunity cost of \$8M/MWY. Contingencies are added in order of decreasing line rating among non-bridge lines.}
 \label{fig:mix_contingency}
\end{figure}

Figure~\ref{fig:mix_contingency} shows how the optimal investment mix responds to the size of the N-1 contingency set, with $\alpha = 0.80$ and an opportunity cost of \$8M/MWY. Note that total installed capacity rises from 266\,MW with 10 contingencies (baseline case) to 482\,MW with 40, under a recomputed heuristic cap on total investment ensuring feasibility given each new contingency set. Backup generation accounts for most of this growth, it increases from 114\,MW to 287\,MW as more outage states require the datacenter to ride through grid disruptions on its own. Between 20 and 30 contingencies, co-located generation and transmission trade places: co-generation falls from 128\,MW to 59\,MW, while transmission grows from 25\,MW to 137\,MW. The mix then levels off, with the 30- and 40-contingency cases yielding nearly identical portfolios, which suggests the additional lines in that range rarely bind.

\section{Experimental sequence}
\label{appdx:experiments}
\begin{table*}[t]
\centering
\caption{Overview of the numerical experiments, in the order presented.}
\label{tab:experimental-roadmap}
\small
\setlength{\tabcolsep}{4pt}
\renewcommand{\arraystretch}{1.15}
\begin{tabularx}{\textwidth}{@{}
 >{\raggedright\arraybackslash}p{0.18\textwidth}
 >{\raggedright\arraybackslash}X
 >{\raggedright\arraybackslash}X
 >{\raggedright\arraybackslash}p{0.15\textwidth}
 @{}}
\toprule
\textbf{Experiment} &
\textbf{Question addressed} &
\textbf{Change from baseline} &
\textbf{Procedure} \\
\midrule
Baseline &
How do the resources work together to supply the facility over time? &
None. &
Optimized the portfolio. \\
\addlinespace
Value of delayed energization &
How does the value of earlier computing service affect investment? &
Varied the opportunity cost of unserved compute, $c^P$. &
Reoptimized for each value. \\
\addlinespace
Transmission conservatism &
How do completion assumptions affect investment and energization? &
Varied $\alpha$, which determines the assumed transmission delivery schedule. &
Reoptimized for each schedule. \\
\addlinespace
Unexpected-delay stress tests &
How do selected portfolios perform when transmission delivery differs from the planning assumption? &
Shifted transmission delivery earlier or later for portfolios selected at different $\alpha$. &
Held investments fixed and reoptimized operation. \\
\addlinespace
Co-located generation lead time &
How does the delivery time of local generation affect its value? &
Varied the co-located generation lead time. &
Reoptimized for each lead time. \\
\addlinespace
Diesel--battery backup &
How does carbon pricing affect the choice of backup technology? &
Added battery backup as an option and varied the carbon price applied to backup operation. &
Reoptimized for each carbon price. \\
\addlinespace
Flexible computing &
How does workload deferral change the required supply portfolio? &
Varied the share of computing load eligible for short-term deferral. &
Reoptimized for each flexible share. \\
\addlinespace
Connection location &
How do local network conditions affect the portfolio and energization? &
Changed the connection bus and recalculated its investment-capacity cap. &
Reoptimized for each site. \\
\bottomrule
\end{tabularx}
\par\smallskip
\begin{minipage}{\textwidth}
\footnotesize
Unless indicated otherwise, each experiment retained the baseline assumptions.
\end{minipage}
\end{table*}
\end{document}